\documentclass[twocolumn]{aastex63}

\usepackage{amsmath}
\usepackage{natbib}
\usepackage{multirow} 
\usepackage{anyfontsize}
\usepackage{indentfirst}
\usepackage{comment}
\usepackage{booktabs}
\usepackage{bigints}
\usepackage{mathrsfs,amsmath} 
\usepackage{makecell}
\usepackage{graphicx}

\usepackage[normalem]{ulem}
\useunder{\uline}{\ul}{}
\usepackage{lineno}
\usepackage{hyperref}
\usepackage{ulem}
\usepackage{cancel}

\hypersetup{linkcolor=magenta,citecolor=cyan,filecolor=yellow,urlcolor=blue}

\received{ddmmyyyy}
\revised{\today}
\accepted{ddmmyyyy}
\published{ddmmyyyy}

\shorttitle{GRB 250702B}
\shortauthors{Cui et al.}

\begin{document}

\title{Episodic Prompt Emission in the Ultra-long GRB 250702B: Jet Precession in a Black Hole Accretion System}

\author{Zhi-Li~Cui}
\affiliation{Institute of Fundamental Physics and Quantum Technology, Ningbo University, Ningbo, Zhejiang 315211, People's Republic of China}
\affiliation{School of Physical Science and Technology, Ningbo University, Ningbo, Zhejiang 315211, People's Republic of China}

\author[0000-0002-1343-3089]{Liang Li}
\affiliation{Institute of Fundamental Physics and Quantum Technology, Ningbo University, Ningbo, Zhejiang 315211, People's Republic of China}
\affiliation{School of Physical Science and Technology, Ningbo University, Ningbo, Zhejiang 315211, People's Republic of China}
\affiliation{BINGO Center, Ningbo University, Ningbo, Zhejiang 315211,  People's Republic of China}
\affiliation{Zhejiang Key Laboratory of Extreme Universe, Ningbo University, Ningbo, Zhejiang 315211, People's Republic of China}

\author{Ji-Xin~Cai}
\affiliation{Institute of Fundamental Physics and Quantum Technology, Ningbo University, Ningbo, Zhejiang 315211, People's Republic of China}
\affiliation{School of Physical Science and Technology, Ningbo University, Ningbo, Zhejiang 315211, People's Republic of China}

\author{Wei-Hua Lei}
\affiliation{School of Physics, Huazhong University of Science and Technology, Wuhan 430074, China}

\author{Rong-Gen~Cai}
\affiliation{Institute of Fundamental Physics and Quantum Technology, Ningbo University, Ningbo, Zhejiang 315211, People's Republic of China}
\affiliation{Zhejiang Key Laboratory of Extreme Universe, Ningbo University, Ningbo, Zhejiang 315211, People's Republic of China}

\correspondingauthor{Liang Li, and Rong-Gen~Cai}
\email{liliang@nbu.edu.cn; cairg@itp.ac.cn}

\begin{abstract}

We analyze the temporal and spectral properties of the three widely separated prompt-emission episodes (D, B, and E) of GRB 250702B/EP 250702a, detected by Fermi/GBM. Their $T_{90}$ durations are 67.3, 116.5, and 231.2~s, respectively, and the available empirical diagnostics are broadly consistent with the long GRB population. The two observer-frame quiescent intervals, $\sim2728$ and $\sim8667$~s, are longer than those of all other events in the selected prompt-emission comparison sample. We examine whether the episodic emission can be explained by a Blandford--Znajek-powered jet whose viewing angle is modulated by Lense--Thirring precession of a misaligned, two-zone accretion disk. Assuming that the three episode peaks correspond to successive precession cycles, we require the cumulative precession phase to advance by $2\pi$ between adjacent peaks. Using the observed peak luminosities and phase closure conditions, we construct an illustrative solution with an increasing precession timescale. The inferred accretion history and mass supply depend on the adopted disk structure, wind prescription, and viewing geometry. The model provides a possible geometric explanation for the separated episodes, but does not uniquely establish jet precession or the progenitor identity.

\end{abstract}


\section{Introduction} \label{sec:intro}

Gamma-ray bursts (GRBs) are conventionally divided into long-soft and short-hard populations \citep{1993ApJ...413L.101K}, broadly associated with massive star collapse (Type II) and compact-object mergers (Type I), respectively \citep{2006ARA&A..44..507W,2009ApJ...703.1696Z,2014ARA&A..52...43B}. This correspondence is not universal: GRB 060614 had a long duration but shared several properties with short GRBs \citep{2006Natur.444.1044G}, whereas the short-duration GRB 200826A was associated with massive star collapse \citep{2021NatAs...5..911Z}. At the long-duration end, events such as GRB 091024A, GRB 101225A, GRB 111209A, and GRB 130925A exhibited high energy activity extending over thousands of seconds and are commonly discussed as ultra-long GRBs (ULGRBs; \citealp{2013ApJ...778...54V,2011Natur.480...72T,2013ApJ...766...30G,2014MNRAS.444..250E}). Whether ULGRBs represent the long-duration tail of the ordinary long GRB population or require distinct progenitors remains debated \citep{2014ApJ...781...13L,2015JHEAp...7...44L}. Their prolonged activity poses a challenge to standard collapsar models with compact progenitors, which must sustain the energy supply to a relativistic jet over these timescales \citep{2013ApJ...766...30G,2013ApJ...778...67N}. Proposed explanations include the collapse of supergiant stars, whose extended envelopes can supply accreting material for longer periods \citep{2013ApJ...766...30G,2013ApJ...778...67N}, and tidal disruption events (TDEs), including the disruption of white dwarfs by intermediate-mass black holes \citep{2014ApJ...781...13L,2015JHEAp...7...44L}.

On 2025 July 2, the \textit{Fermi} Gamma-ray Burst Monitor (GBM) reported what initially appeared to be three separate bursts, GRB 250702D, GRB 250702B, and GRB 250702E \citep{2025GCN.40883....1F,2025GCN.40886....1F,2025GCN.40890....1F}. The event was also detected by \textit{Swift}/BAT \citep{2025GCN.40903....1D}, Konus-Wind \citep{2025GCN.40914....1F}, SVOM/GRM \citep{2025GCN.40923....1S}, and several other facilities. The GBM team later concluded that the three triggers (250702D, 250702B, and 250702E) were produced by a single transient source \citep{2025GCN.40891....1N,2025GCN.40931....1N}, which is now designated GRB 250702B/EP 250702a. The three GBM-triggered episodes span approximately 3.2~hr \citep{2025ApJ...995L...2A}, while multi-instrument observations indicate gamma-ray activity extending over approximately $2.5\times10^{4}$~s \citep{2026MNRAS.545f2019N}. Near-infrared observations with VLT/HAWK-I revealed a rapidly fading, extremely red counterpart and an underlying extended source with a disk-like morphology \citep{2025GCN.40961....1L}. Follow-up spectroscopy with the \textit{James Webb Space Telescope} (JWST) placed the source at $z = 1.036$ and showed that its host is among the brightest and most spatially extended GRB hosts known \citep{2026ApJ...997L...4G}. Both \cite{2025ApJ...994L..46C} and \cite{2026ApJ...997L...4G} further found that the host is exceptionally massive and heavily obscured by dust, which makes the occurrence of a GRB in such an environment highly unusual. Hereafter, we refer to this event as GRB 250702B.

Distinct prompt-emission episodes separated by long quiescent time intervals of weak or undetectable emission have been observed in GRB~091024A, GRB~110709B, GRB~220627A and GRB 160425A \citep{2013ApJ...778...54V,2012ApJ...748..132Z,2023A&A...677A..32D,2026ApJ..1003..238L}. These intervals have been attributed to intermittent accretion or to changes in the central engine \citep{2013ApJ...778...54V,2023A&A...677A..32D}. In GRB~110709B, the distinct spectral evolution of the two episodes motivated a model in which the central engine evolves from a magnetar to an accreting black hole \citep{2012ApJ...748..132Z}. Differences between episodes are also evident in GRB~160425A, where the two components, separated by a quiescent interval of $\sim$256~s, display short-like and long-like properties, respectively, in their durations, spectra, variability timescales, and spectral lags \citep{2026NatAs.tmp..240L}.
Alternatively, the quiescent intervals may be geometric in origin: changes in the jet direction can reduce the observed flux even while the central engine remains active. In the tidal disruption event (TDE) AT2020afhd, quasi-periodic X-ray variability and correlated radio variations have been interpreted as Lense--Thirring driven disk-jet coprecession \citep{2025SciA...11y9068W}. Jet precession has been invoked to model repeating emission episodes \citep{2023ApJ...945...17G}. For GRB~220408B, similarities in the light-curve profiles, spectral evolution, and spectral lags motivated a precession interpretation, and its light curve was fitted with a precessing and nutating jet with a characteristic precession period of $\sim$18.4~s \citep{2023RAA....23k5023Z}. Longer gaps require these geometric models to account for correspondingly longer intervals of suppressed emission. In their discussion of GRB~220627A, \citet{2023A&A...677A..32D} noted that the time-dependent jet tilting invoked in three-dimensional simulations to explain quiescent intervals of $\sim$1-100~s may not account for the $\sim$600~s gap observed in this burst. The much longer and unequal episode separations of GRB~250702B motivate examining whether a precessing jet can account for the timing and radiative properties of its three GBM-triggered episodes.

Several interpretations have been proposed for GRB 250702B, including the collapse of a supergiant star \citep{2026ApJ...997L..45Z}, a merger between a stellar-mass black hole and a helium star \citep{2026MNRAS.545f2019N}, and a tidal disruption event \citep{2025ApJ...990L..28L,2025A&A...703L...2O,2026SciBu..71..538L}. In particular, repeated partial disruptions of a white dwarf by an intermediate-mass black hole have been invoked to explain its episodic emission and subsequent evolution \citep{2026MNRAS.546ag005E,2026arXiv260223299Y}. The afterglow and host-galaxy observations still allow several progenitor scenarios \citep{2025ApJ...994L..46C,2026ApJ...997L...4G}. The temporal structure provides another way to examine the source: possible quasi-periodic oscillations have been reported within individual gamma-ray episodes \citep{2025ApJ...994...21S}, while \citet{2025ApJ...995L...2A} proposed a precessing, magnetically dominated jet to explain the emission episodes separated on much longer timescales. Assessing this interpretation requires distinguishing the timescale of geometric modulation from the duration of energy supply needed to sustain the jet.

In this work, we analyze the three GBM-triggered gamma-ray emission episodes, GRB~250702D, GRB~250702B, and GRB~250702E, hereafter denoted D, B, and E, respectively. Throughout this paper, ``episode'' denotes one of the three separated prompt-emission intervals, D, B, and E, whereas ``pulse'' refers to an individual temporal feature within an episode. Using \textit{Fermi}/GBM data, we measure their temporal and spectral properties, compare them with the empirical distributions of long and short GRBs, and place their separations in the context of other GRBs with distinct emission episodes. We then examine a jet model in which Lense--Thirring precession changes the viewing angle of a Blandford--Znajek-powered outflow. Under the adopted assumptions for the black hole, accretion flow, and jet, we use the measured luminosities and episode separations to assess the accretion parameters and precession timescales required by this interpretation. The paper is organized as follows.  Section~\ref{sec:Meth} describes the data analysis methods, and Section~\ref{sec:Results} presents the observational results. The precessing jet interpretation and its implications are discussed in Section~\ref{sec:Dis}, followed by our conclusions in Section~\ref{sec:Con}. Throughout the paper, the standard $\Lambda$-CDM cosmology with the parameters $H_{0}= 67.4$ ${\rm km s^{-1}}$ ${\rm Mpc^{-1}}$, $\Omega_{M}=0.315$, and $\Omega_{\Lambda}=0.685$ is adopted \citep{PlanckCollaboration2018}.

\section{Methodology} \label{sec:Meth}

\subsection{Data Reduction} \label{sec:reduction}

GRB 250702B was detected by $Fermi$/GBM as three separate triggers, corresponding to the episodes D, B, and E \citep{2025GCN.40883....1F,2025GCN.40886....1F,2025GCN.40890....1F}. The three triggers were later confirmed to originate from the same transient source \citep{2025GCN.40891....1N,2025GCN.40931....1N}. We take the trigger time of the first episode D as the reference epoch $T_{0}$ throughout this work.

We use the public $Fermi$/GBM data retrieved from the HEASARC archive\footnote{\url{https://heasarc.gsfc.nasa.gov/W3Browse/fermi/fermigbrst.html} \label{fn: fermi catlog}} and the Fermi Science Support Center. For each episode, we adopt both the time-tagged event (TTE) data and the continuous spectroscopy (CSPEC) data. The TTE data provide the highest temporal resolution and are used for the temporal analysis and for the construction of the background-subtracted light curves, while the CSPEC data provide the full time coverage needed for the spectral analysis of the three widely separated episodes. The TTE and CSPEC data are processed with the corresponding detector response files (RSP; we give priority to using the RSP2 file) generated for the same trigger and detector combination.

Because the three episodes differ significantly in brightness, for each episode, we select the NaI detectors with the smallest angle to the source direction and the BGO detector with the largest effective area, following the standard GBM spectral-analysis procedure \citep{2009ApJ...702..791M}. The NaI detectors provide coverage in the $8$-$1000$ keV range and the BGO detector in the $0.2$-$40$ MeV range. In practice, we use the NaI detectors for the low energy part of the spectrum and the BGO detector for the high energy part.

We place all photon arrival times on a common observer-frame time axis with $t_{\rm obs}=0$ at the trigger time $T_0$ of episode D. For the model calculations in Section \ref{sec:Dis}, we use the source-frame time $t=t_{\rm obs}/(1+z)$. For each episode, the background is fitted independently over background intervals adjacent to the source window, chosen to be free of significant emission. A linear background model is adopted for all three episodes, and the fitted background is subtracted from the source interval.

Because the three episodes have different background levels, we plot the net count rate after background fitting directly on the common time axis. The resulting net count rate light curves are then used to construct the overall light curve of the three episodes relative to $T_{0}$ (The background subtraction and the choice of bin width are applied only for the purpose of displaying the overall light curve, and do not enter the temporal, spectral, or energetic analyses presented below).

\subsection{Temporal Analysis} \label{sec:temporal}

The temporal analysis is based on background-subtracted light curves constructed from the $Fermi$/GBM TTE data described in Section \ref{sec:reduction}. For each episode, the TTE events are binned into a uniform time grid over the source interval, and the counts in each bin are converted into a count rate. We adopt a common bin size for the three episodes so that their temporal properties can be compared directly.

The duration $T_{90}$ is derived from the background-subtracted cumulative counts curve $C(t)$, over a time window [$T_{\rm start}$, $T_{\rm stop}$] encompassing the emission. The maximum cumulative count $C_{\rm max}(t)$, is used to define the $5\%$ and $95\%$ levels as $C_{05}=0.05C_{\rm max}(t)$ and $C_{95}=0.95C_{\rm max}(t)$. The corresponding times $T_{05}$ and $T_{95}$ are then determined by locating the samples in the discrete time series that minimize $|C(t)-C_{05}|$ and $|C(t)-C_{95}|$, and $T_{90}$ is defined as $T_{90}=T_{95}-T_{05}$.

The quiescent time interval between two consecutive episodes is defined as
\begin{align}
    t_{\rm {gap}}^{(i \rightarrow i+1)}=t_{{\rm start},i+1}-t_{{\rm end},i},
\end{align}
where $t_{{\rm start},i+1}$ is the start time of the later episode and $t_{{\rm end},i}$ is the end time of the earlier one. In addition to the quiescent intervals, we also measure the peak-to-peak time intervals in the source frame,
\begin{align}
    \Delta t_{\rm {peak}}=\frac{t_{i+1}-t_{i}}{1+z},
\end{align}
where $t_{i}$ is the time of the peak count rate of the $i$-th episode, is defined as the maximum of the count rate light curve within the source interval of each episode. The quiescent time intervals are used in the statistical comparison with other GRBs with multiple prompt-emission episodes in Section \ref{sec:gaps}, while the peak-to-peak time intervals are used in the precession phase closure condition in Section \ref{sec:LT_BZ_model}. The effective observation time and the background statistics enter the determination of the quiescent intervals through the requirement that the emission fully returns to the background level.

We estimate the minimum variability timescale (MVT), $\Delta t_{\rm min}$, for each episode using the Haar-wavelet structure-function method \citep{2014ApJ...787...90G,2015ApJ...811...93G}. For each background-subtracted light curve, we compute the Haar scaleogram $\sigma_{X,\Delta t}$ as a function of the timescale $\Delta t$, using the measured count-rate uncertainties. The scaleogram first rises linearly with $\Delta t$ and then breaks to a flatter regime; we identify $\Delta t_{\rm min}$ as the break timescale by fitting a broken power law to the scaleogram, with an initial $\sigma_{X,\Delta t}\propto\Delta t$ behavior followed by a plateau. This yields $\Delta t_{\rm min}$ and its $1\sigma$ uncertainty.

We measure the spectral lag $\tau_{\rm lag}$ for each episode using the cross-correlation function (CCF; \citealp{1995A&A...300..746C,1997ApJ...486..928B,2000ApJ...534..248N,2010ApJ...711.1073U}) method. For $Fermi$/GBM, we use the $25$-$50$ keV band as low-energy reference and the $100$-$300$ keV band as high energy reference, following \cite{2000ApJ...534..248N}. The two light curves are background-subtracted and binned on the same time grid as the temporal analysis, and we use the tabulated uncertainties in each time bin to propagate statistical errors.

For two count rate series $x_i$ and $y_i$, with $i=0,1,2,\ldots,(N-1)$, we adopt the modified CCF of \citet{1997ApJ...486..928B},
\begin{align}
    {\rm CCF}(k\Delta t;x,y)=\frac{\sum_{i=\max(1,1-k)}^{\min(N,N-k)}x_{i}\,y_{(i+k)}}{\sqrt{\sum_{i}x_{i}^{2}\sum_{i}y_{i}^{2}}},
\end{align}
where $\Delta t$ is the time bin duration, $k\Delta t$ ($k=\ldots,-1,0,1,\ldots$) is the time delay, and $x_{i}$ and $y_{i}$ are the count rates in low and high energy bands, respectively. We restrict the lag search to a finite window $|\tau|\leq\tau_{\rm max}$ to avoid spurious edge effects, and adopt the lag $\tau_{\rm lag}$ that maximizes ${\rm CCF}(k\Delta t;x,y)$. The lag uncertainty is estimated via Monte Carlo bootstrap resampling.

The amplitude parameter is defined as $f\equiv F_{\rm p}/F_{\rm b}$, where $F_{\rm p}$ is the peak flux and $F_{\rm b}$ is the average background flux of the burst. To distinguish intrinsically short GRBs from those that appear short due to the trigger threshold, an effective amplitude parameter $f_{\rm eff}\equiv F_{\rm p}^{\prime}/F_{\rm b}$ is introduced for long GRBs, where $F_{\rm p}^{\prime}$ is the peak flux obtained after scaling the original light curve such that the $T_{90}$ duration above the background is reduced to less than 2 seconds \citep{2014MNRAS.442.1922L}. Most intrinsically short GRBs exhibit a higher value of $f$ compared with the $f_{\rm eff}$ of long GRBs. We place each episode on the $T_{90}$-$f(f_{\rm eff})$ plane and compare it with the empirical distributions of Type I and Type II populations \citep{2014MNRAS.442.1922L}.

\subsection{Spectral Analysis and Energetics} \label{sec:spectral}

For each episode, the time-integrated spectrum is extracted over the same source interval used in the temporal analysis. We use the CSPEC data and the corresponding detector response files described in Section \ref{sec:reduction}, and extract spectra from the selected NaI and BGO detectors. The response files are generated for the same trigger and detector combination.

Spectral fitting is performed with the maximum likelihood method implemented in the {\tt 3ML} framework \citep{Vianello2015}. For each episode, we fit the spectra from all selected detectors simultaneously. The best fit parameters are obtained by maximizing the likelihood, and the parameter uncertainties are derived from the likelihood profile around the best fit solution. We adopt the Akaike information criterion (AIC) and the Bayesian information criterion (BIC) to compare different spectral models. We fit each episode with the cutoff power-law (CPL) function as the default model,
\begin{align}
    N_{\rm CPL}(E) = A\left(\frac{E}{100\ \rm keV}\right)^{\alpha}\exp\left(-\frac{E}{E_{\rm c}}\right),
\end{align}
where $A$ is the normalization, $\alpha$ is the low-energy photon index, and $E_\mathrm{c}$ is the cutoff energy, from which the peak energy $E_{\rm p} =(2+\alpha)E_{\rm c}$ of the spectrum can be calculated.
For episodes whose CPL fit does not converge or whose parameters cannot be constrained, we instead adopt the power-law function (PL),
\begin{align}
    N_{\rm PL}(E) = A\left(\frac{E}{100\ \rm keV}\right)^{\alpha},
\end{align}
with two free parameters $A$ and $\alpha$.

Using the best fit spectral model, we compute the observed energy flux in the band $[e_{1},e_{2}]$ as
\begin{align}
    F_{[e_{1},e_{2}]}^{\rm obs} = \int_{e_{1}}^{e_{2}} E\,N(E)\,dE.
\end{align}
The isotropic-equivalent peak luminosity is computed from the energy flux in a time bin centered on the corresponding peak time defined in Section \ref{sec:temporal},
\begin{align}
    L_{\gamma,\rm p,iso} = 4\pi D_{L}^{2}(z)\,F_{[e_{1},e_{2}]}^{\rm obs}\,k_{c},
\end{align}
where we adopt a fixed time bin of 1 second for all three episodes. The isotropic-equivalent energy is
\begin{align}
    E_{\gamma,\rm iso} = \frac{4\pi D_{L}^{2}(z)\,S_{\gamma}\,k_{c}}{1+z},
\end{align}
where $D_{L}(z)$ is the luminosity distance, $S_{\gamma}$ is the fluence obtained by integrating the energy flux over the full episode interval, and $k_{c}$ is the correction factor applied to convert the observed band into a common rest-frame band, with $(E_{1},E_{2})=(1,10^{4})$ keV.

The uncertainties in the derived quantities $S_{\gamma}$, $L_{\gamma,\rm p,iso}$, and $E_{\gamma,\rm iso}$ are propagated from the spectral fit covariance, with $k_{c}$ evaluated at the best fit parameters. For episodes whose CPL fit does not converge, or for which the CPL model is not statistically preferred over the PL model by the AIC and BIC criteria, $E_{\rm p}$ cannot be constrained, and the corresponding quantities that depend on $E_{\rm p}$, such as the Amati relation, the EHD parameter, and the $\epsilon$ parameter, are not derived.

\subsection{Empirical Diagnostics and Comparison Samples} \label{sec:diagnostics}

We compute the hardness ratio (HR) as the fluence ratio in $50$-$300$ keV to that in $10$-$50$ keV, following \cite{2017ApJ...848L..14G}. The fluence in each band is obtained by integrating the background-subtracted count spectrum over the corresponding energy range, and the HR uncertainty is propagated from the statistical errors of the two fluences. We place each episode on the $T_{90}$-HR plane and on the $T_{90}$-MVT plane, and compare its position with the empirical distributions of Type I (short, hard) and Type II (long, soft) populations \citep{2017ApJ...848L..14G,2015ApJ...811...93G}. We adopt $T_{90}=2$ s in the observer-frame as the classical reference boundary between short and long GRBs \citep{1993ApJ...413L.101K}. To quantify the position of each episode relative to the two populations, we visualize the distributions of short and long GRBs with two-dimensional probability densities and $1\sigma$ and $2\sigma$ confidence contours from bivariate normal approximations.

For the Amati relation, we compare the rest-frame peak energy $E_{\rm p,z}=E_{\rm p}(1+z)$ with the isotropic-equivalent energy $E_{\gamma,\rm iso}$ \citep{2006MNRAS.372..233A,2002A&A...390...81A}, and fit a power-law model
\begin{align}
    E_{\rm p,z} = A\left(\frac{E_{\gamma,\rm iso}}{E_{\rm piv}}\right)^{B},
\end{align}
where $E_{\rm piv}$ is a pivot energy chosen to reduce the covariance between $A$ and $B$. For the Norris relation, we compare the isotropic-equivalent peak luminosity $L_{\gamma,\rm p,iso}$ with the spectral lag $\tau_{\rm lag}$, using the empirical lag-luminosity relation for long GRBs \citep{2000ApJ...534..248N},
\begin{align}
    L_{53} = 1.3\left(\frac{\tau_{\rm lag}}{0.01\ \rm s}\right)^{-1.14},
\end{align}
where $L_{53}\equiv L_{\gamma,\rm p,iso}/10^{53}\ \rm erg\ s^{-1}$. We use the Amati and Norris relations as consistency checks for the Type II classification of the three episodes, rather than as absolute classification criteria.

We further adopt two composite parameters that combine energetics, hardness, and duration. The energy-hardness-duration (EHD; \citealp{2020MNRAS.492.1919M}) parameter is defined as
\begin{align}
    {\rm EHD} \equiv E_{\rm p,z,2}\,E_{\rm iso,51}^{-0.4}\,T_{90,i}^{-0.5},
\end{align}
where $E_{\rm p,z,2}\equiv E_{\rm p,z}/10^{2}\ \rm keV$, $E_{\rm iso,51}\equiv E_{\gamma,\rm iso}/10^{51}\ \rm erg$, and $T_{90,i}=T_{90}/(1+z)$. The $\varepsilon$ parameter \citep{2010ApJ...725.1965L} is defined as
\begin{align}
    \varepsilon \equiv \frac{E_{\gamma,\rm iso,52}}{E_{\rm p,z,2}^{5/3}},
\end{align}
where $E_{\gamma,\rm iso,52}\equiv E_{\gamma,\rm iso}/10^{52}\ \rm erg$. We place each episode on the ${\rm EHD}$-$T_{90,i}$ plane and the $\log\varepsilon$-$\log T_{90,z}$ plane, with $T_{90,z}=T_{90}/(1+z)$. Then we adopt ${\rm EHD} \simeq 2.6$ and $\varepsilon \simeq 0.03$ \citep{2020MNRAS.492.1919M,2010ApJ...725.1965L} as the classical reference boundary between short and long GRBs, and visualize their distributions with two-dimensional probability densities consistently.

To assess the uniqueness of the quiescent time intervals in GRB 250702B, we compile a comparison sample of quiescent GRBs from \cite{2018ApJ...862..155L} and \cite{2022ApJ...928..152L}. These studies systematically analyzed the quiescent times in samples of 102 Fermi-detected GRBs and 52 Swift-detected GRBs. In addition, we include several long-duration GRBs with multiple prompt-emission episodes with distinct quiescent time intervals (GRB 041219A, GRB 050820A, GRB 091024A, GRB 110709B, GRB 220627A, and GRB 160425A; \citealp{2005Natur.435..178V,2006ApJ...652..490C,2013ApJ...778...54V,2012ApJ...748..132Z,2023A&A...677A..32D,2026NatAs.tmp..240L}). For each burst, the quiescent time interval $t_{\rm gap}$ is defined as the time during which the emission falls completely to the background level, measured from the end of one emission episode to the start of the next. This definition is applied uniformly to the comparison sample and to GRB 250702B, so that the two can be compared directly.

\section{Results}\label{sec:Results}

\subsection{Temporal Properties of the Three Episodes}\label{sec:temporal_results}

\begin{figure*}
\centering
\includegraphics[angle=0,scale=0.52]{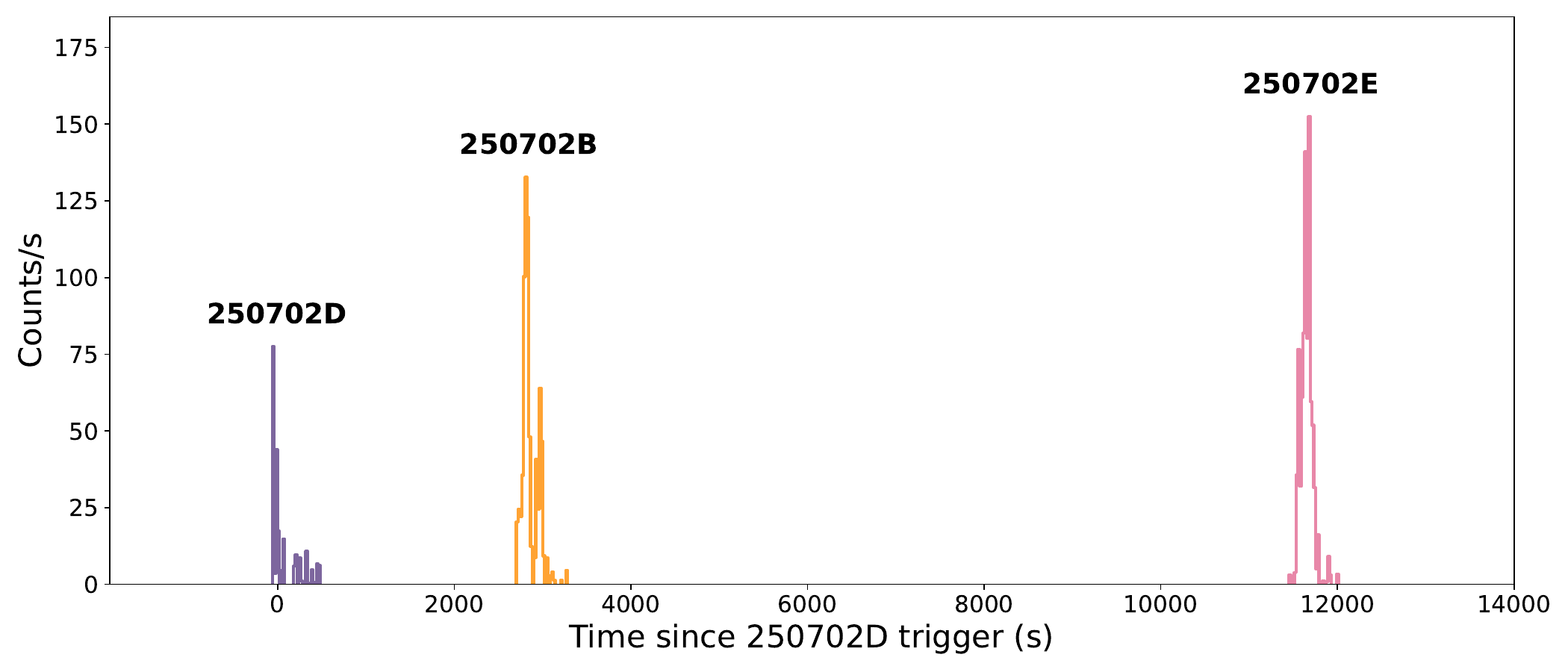}
\caption{The background-subtracted light curves of the three episodes of GRB 250702B relative to the trigger time of the first episode D. The background is fitted and subtracted separately for each episode, and the resulting net count rate is plotted directly on the common time axis. The light curves are binned with a uniform time resolution of 20 s.}
\label{fig:LightCurve}
\end{figure*}

We take the $Fermi$/GBM trigger time of the first episode D (13:09:02.034 UT on 2025-07-02, $Fermi$/GBM trigger 773154547/250702548)\textsuperscript{\ref{fn: fermi catlog}} as the reference epoch $T_{0}$. The background-subtracted light curves of the three episodes are constructed as described in Section \ref{sec:reduction}. The resulting overall light curve is shown in Figure \ref{fig:LightCurve}. The three emission episodes are clearly separated and distributed over a total time span exceeding $10^{4}$ s. Each episode consists of a single dominant pulse with no overlap with the adjacent episodes, and the emission between the episodes returns to the background level.

The gamma-ray emission time interval of D is [$T_0-60\, \mathrm{s} \sim T_0+15\, \mathrm{s}$], and the duration $T_{90}$ is $\sim67.3$ s. B spans $[T_{0}+2743\, \mathrm{s},\,T_{0}+2874\, \mathrm{s}]$ and has $T_{90}\sim116.5$ s. E spans $[T_{0}+11541\, \mathrm{s},\,T_{0}+11794\, \mathrm{s}]$ with $T_{90}\sim231.2$ s. All three episodes satisfy the standard duration criterion for long GRBs, $T_{90}>2$ s \citep{1993ApJ...413L.101K}. The time intervals covered by the three episodes and their durations are summarized in Table \ref{tab:properties_1}.

Between the three episodes, the emission drops to the background level and remains there for extended periods. The quiescent time interval between D and B is $t_{\rm gap}^{\rm (D\to B)}\sim2728$ s, and that between B and E is $t_{\rm gap}^{\rm (B\to E)}\sim8667$ s, where each interval is measured from the end of one episode to the start of the next. We also measure the peak-to-peak time intervals $\Delta t_{\rm peak}$ between consecutive episodes, which are $\sim1412$ s and $\sim4355$ s respectively in the source frame. It is worth noting that the two quiescent time intervals reach $10^3$ seconds, which is much longer than the duration of the three episodes. This indicates that the event is dominated by the two long quiescent time intervals rather than by the emission episodes themselves.

\subsection{Spectral Properties and Energetics}\label{sec:spectral_results}

Following the procedure described in Section \ref{sec:spectral}, D and E are adopted by the CPL function, however, the CPL function fit does not converge with B, and the PL function is used instead. For D, the CPL fit gives the spectral photon index $\alpha=-0.60^{+0.41}_{-0.40}$ and the peak energy $E_{\rm p}=414^{+672}_{-290}$ keV, E has $\alpha=-1.05\pm0.09$ and $E_{\rm p}=1476^{+1416}_{-732}$ keV. For B, the PL function fit gives $\alpha=-1.72\pm0.06$, and the peak energy can not be constrained (Table \ref{tab:properties_1}).

The fluence, peak luminosity, and isotropic-equivalent energy of the three episodes are also listed in Table \ref{tab:properties_1}. The fluence $S_{\gamma}$ increases from D to E, $(7.2^{+2.8}_{-3.8})\times10^{-6}\ \rm erg\ cm^{-2}$ for D, $(2.6^{+0.4}_{-0.3})\times10^{-5}\ \rm erg\ cm^{-2}$ for B, and $(8.2^{+1.6}_{-2.6})\times10^{-5}\ \rm erg\ cm^{-2}$ for E. The corresponding isotropic-equivalent energies $E_{\gamma,\rm iso}$ are $(2.1^{+0.8}_{-1.1})\times10^{52}\ \rm erg$ for D, $(7.7^{+1.2}_{-0.9})\times10^{52}\ \rm erg$ for B, and $(2.4^{+0.5}_{-0.8})\times10^{53}\ \rm erg$ for E. In contrast, the peak luminosities $L_{\gamma,\rm p,iso}$ are comparable among the three episodes, $(1.0\pm0.2)\times10^{52}\ \rm erg\ s^{-1}$ for D, $(7.7^{+1.3}_{-1.1})\times10^{51}\ \rm erg\ s^{-1}$ for B, and $(7.2^{+2.2}_{-2.4})\times10^{51}\ \rm erg\ s^{-1}$ for E.

Not all spectral and energetic quantities could be compared across the three episodes on an equal footing. The fluence, the isotropic-equivalent energy, and the peak luminosity are derived for all three episodes and are directly comparable, since they do not depend on the choice of the spectral model in a strong way. The spectral photon index $\alpha$ is also available for all three episodes, but its value depends on the adopted spectral model, and the PL and CPL fits do not cover the same parameter space. The peak energy $E_{\rm p}$ is constrained only for D and E, and could not be derived for B, so that any comparison involving $E_{\rm p}$ is restricted to D and E. Consequently, the Amati relation, the EHD parameter and the $\varepsilon$ parameter, all of which require $E_{\rm p}$ are only computed for D and E.

The clearest trend among the three episodes is the increase of fluence and isotropic-equivalent energy from D to E, which is larger than the measurement uncertainties. The available spectral parameters do not allow for a firm statement on spectral evolution in the three episodes, because B lacks a constrained $E_{\rm p}$. Therefore we do not interpret the different best-fit models as evidence for different radiation mechanisms, the model choice simply reflects whether the cutoff energy can be constrained by the data.

\subsection{Comparison with Long and Short GRB Populations}\label{sec:comparison}

\begin{figure*}[p]
\centering
{\bf a}\includegraphics [width=0.48\columnwidth]{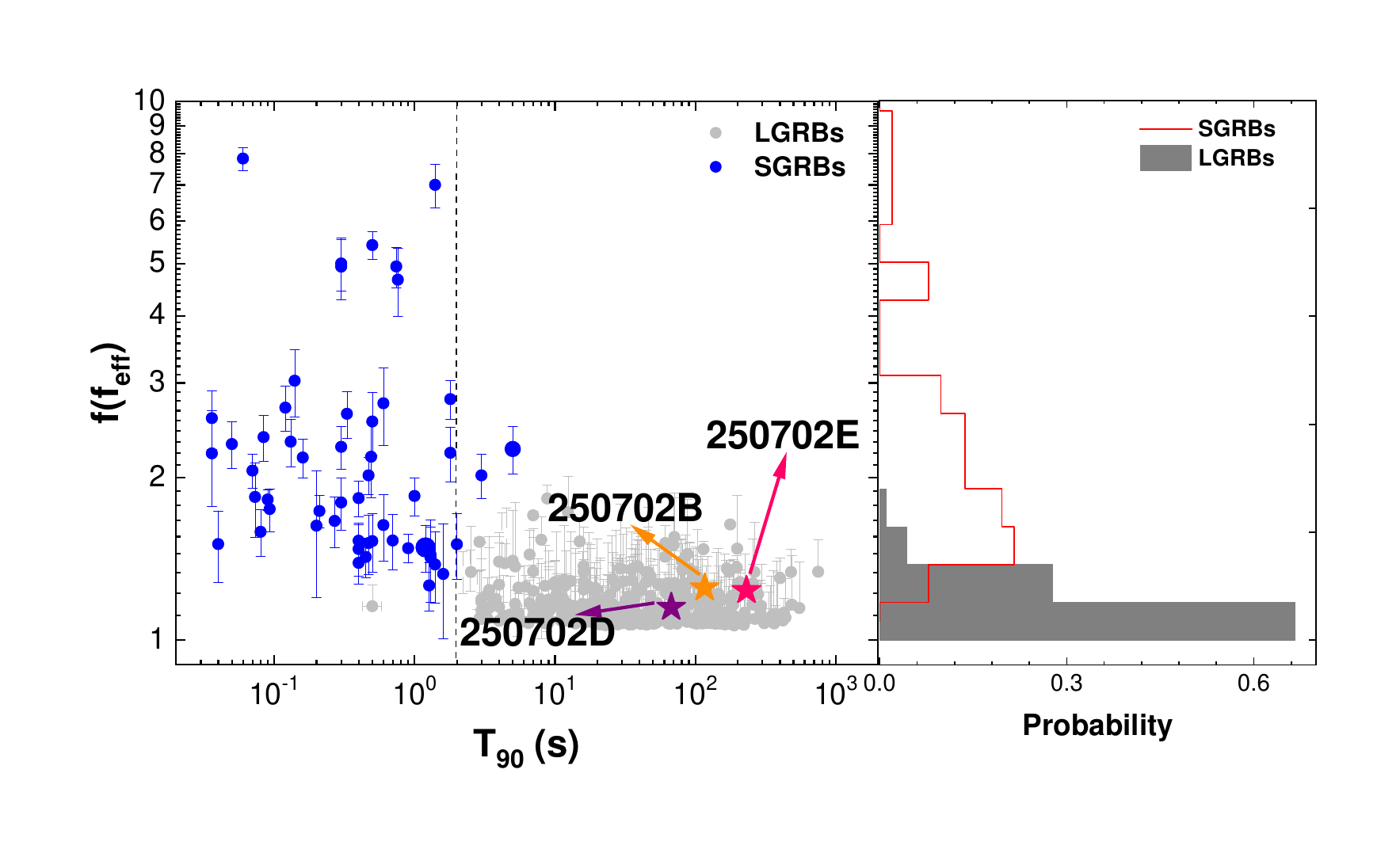}
{\bf b}\includegraphics [width=0.45\columnwidth]{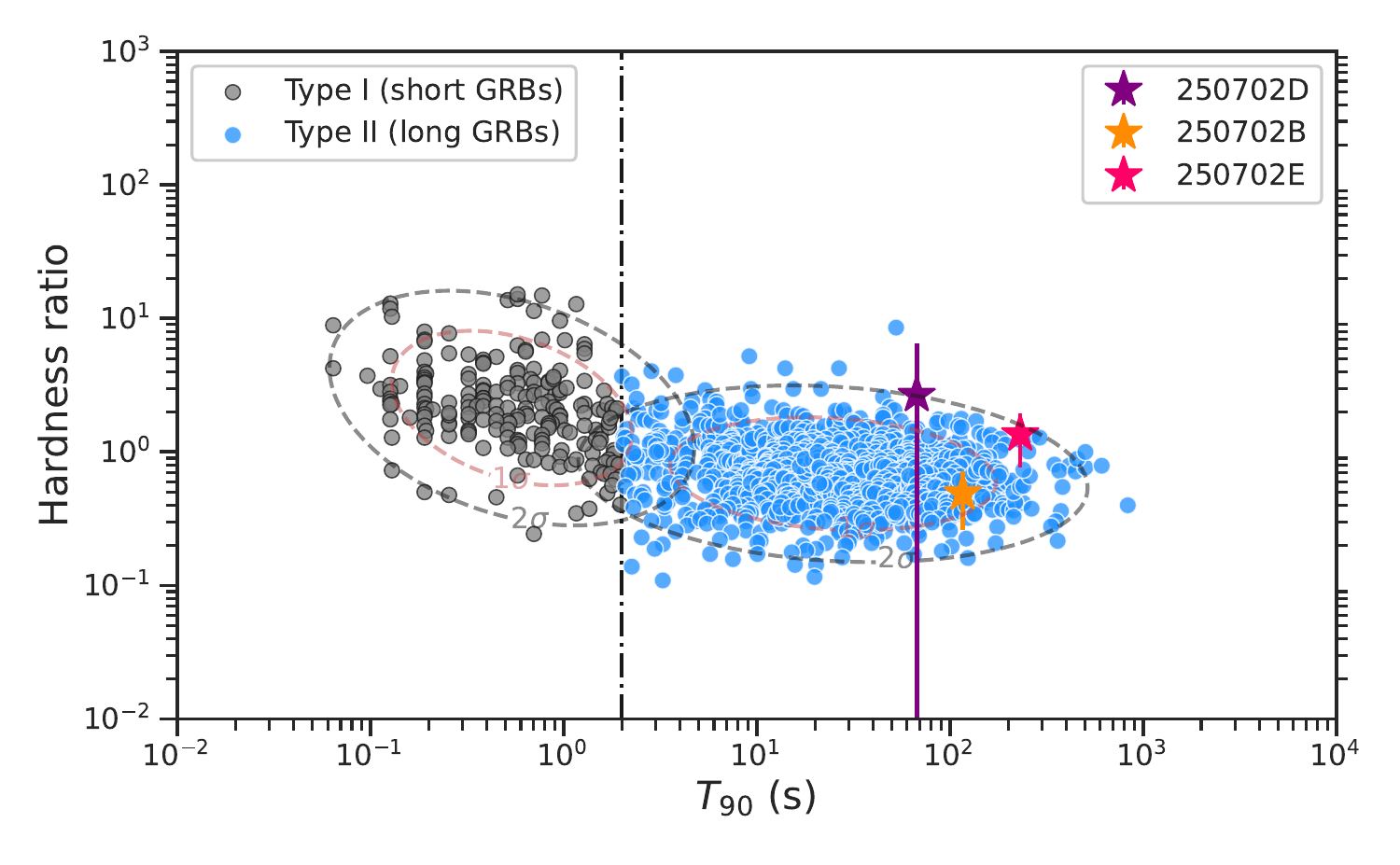}
{\bf c}\includegraphics [width=0.45\columnwidth]{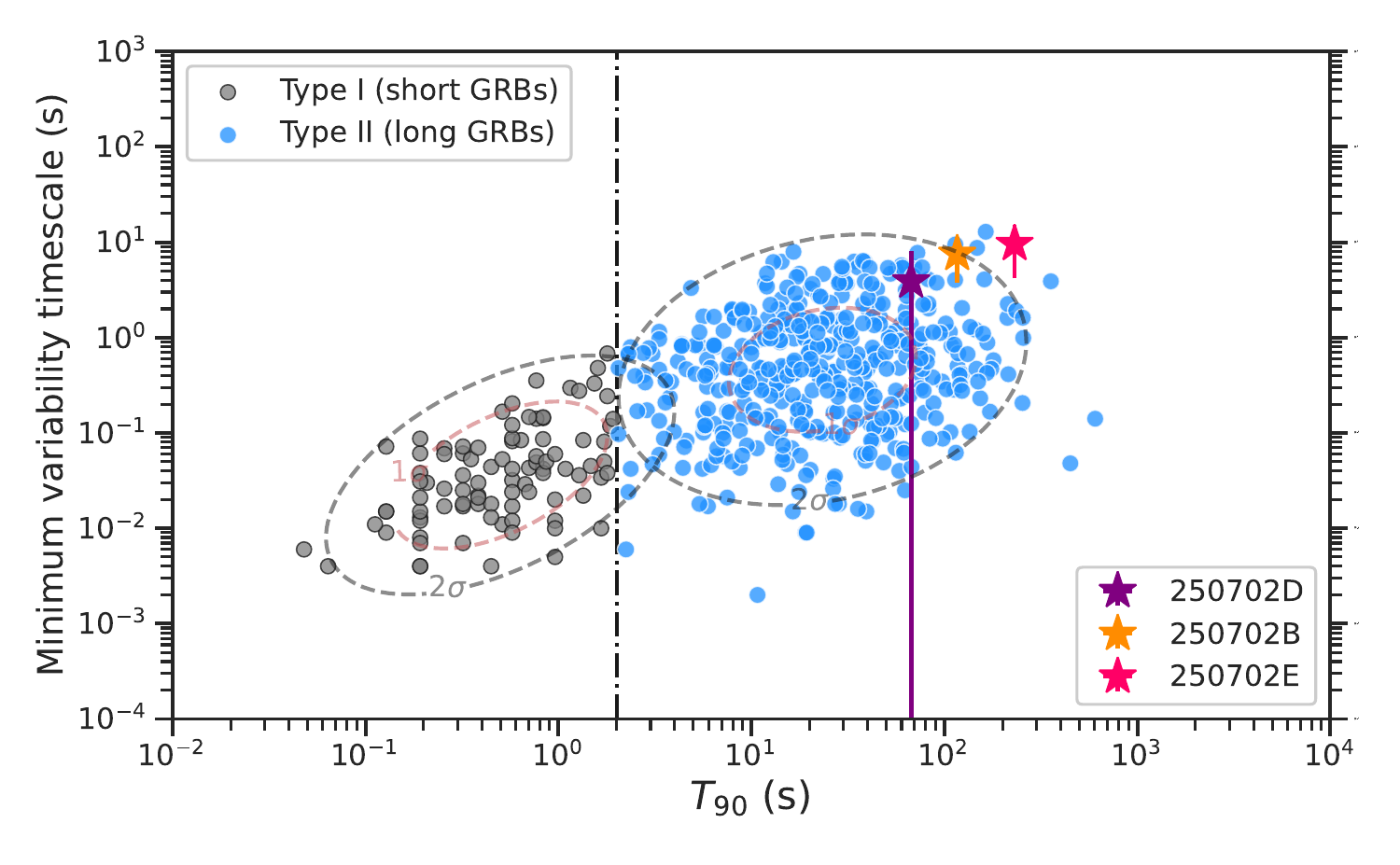}
{\bf d}\includegraphics [width=0.45\columnwidth]{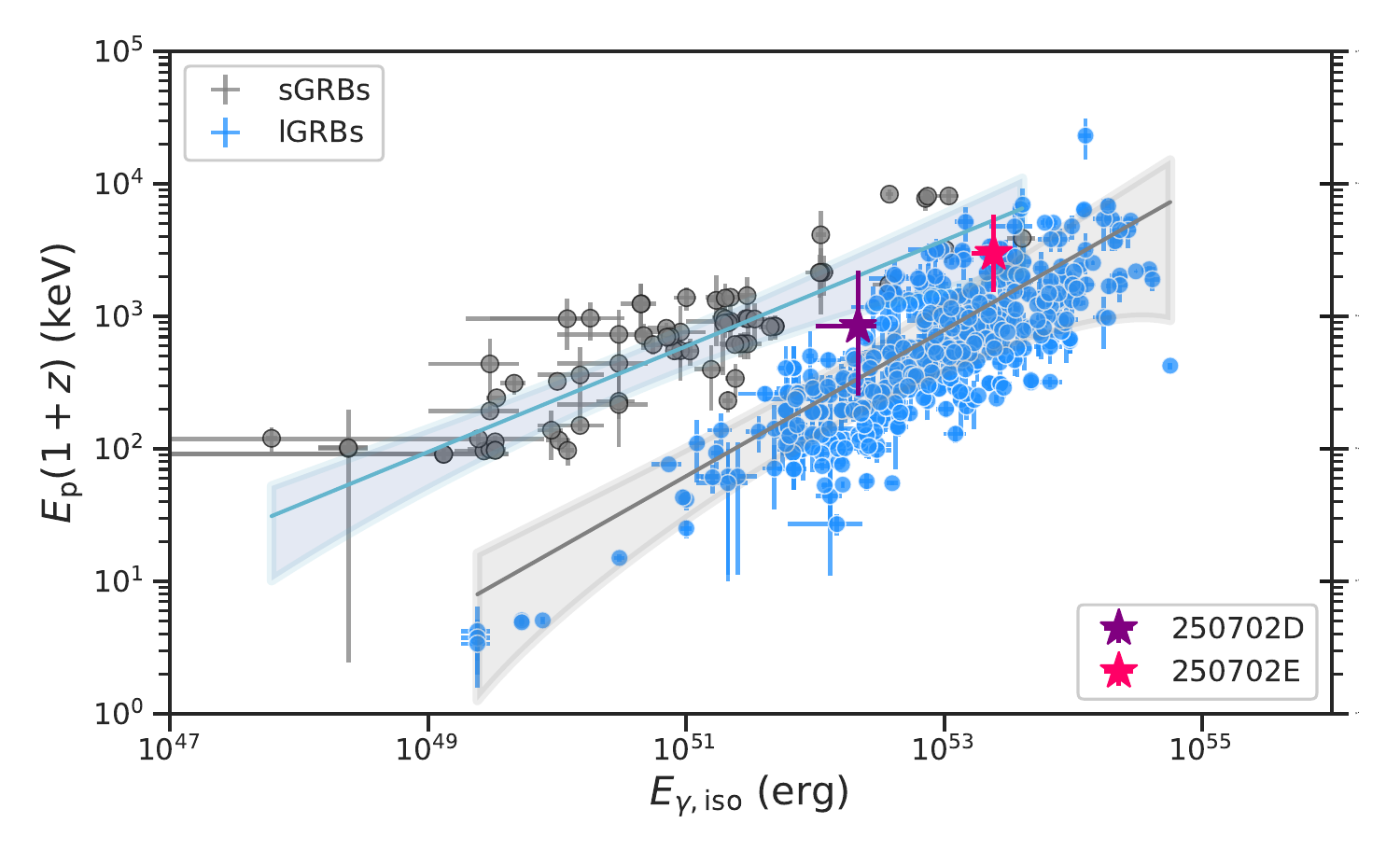}
{\bf e}\includegraphics [width=0.45\columnwidth]{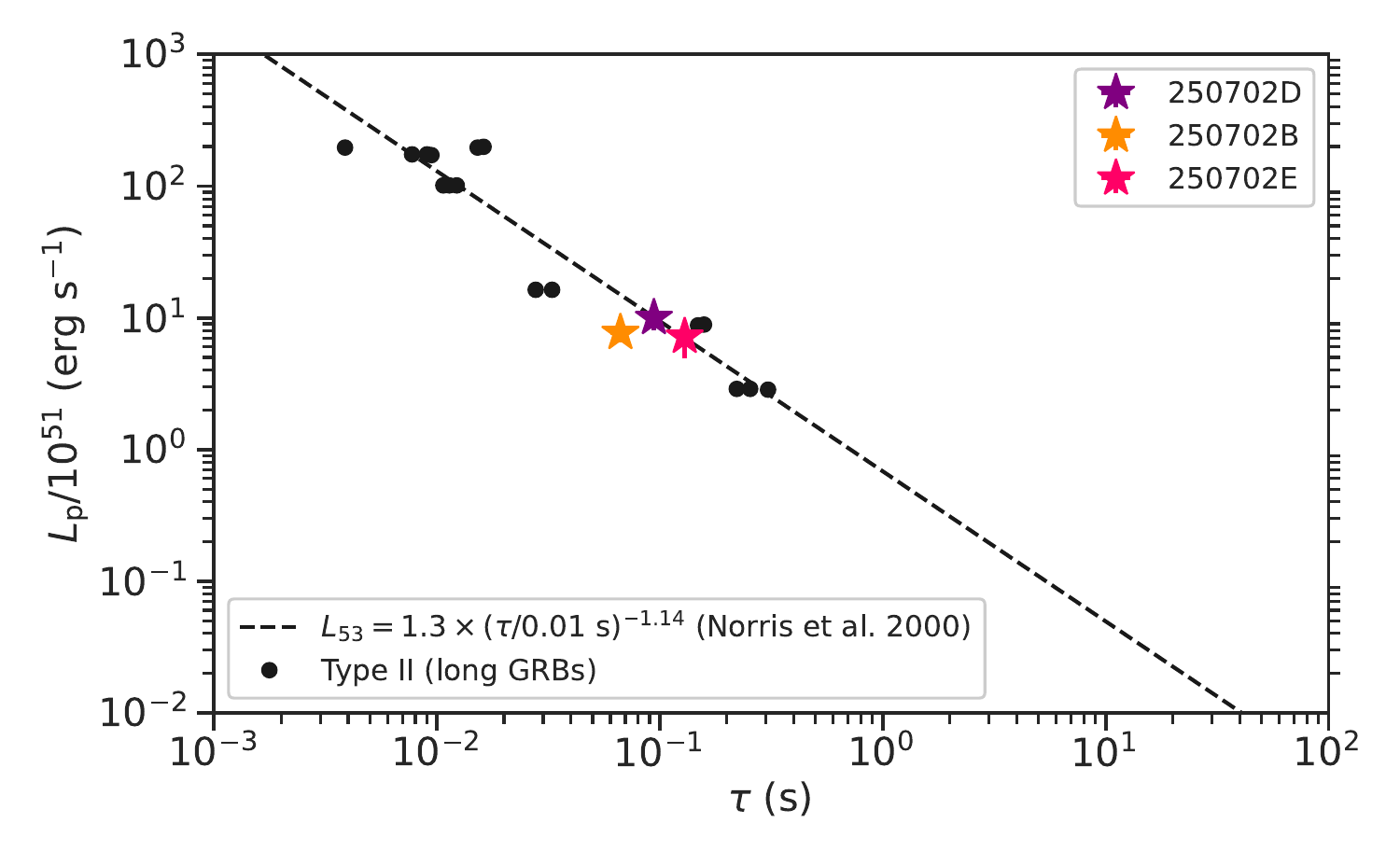}
{\bf f}\includegraphics [width=0.45\columnwidth]{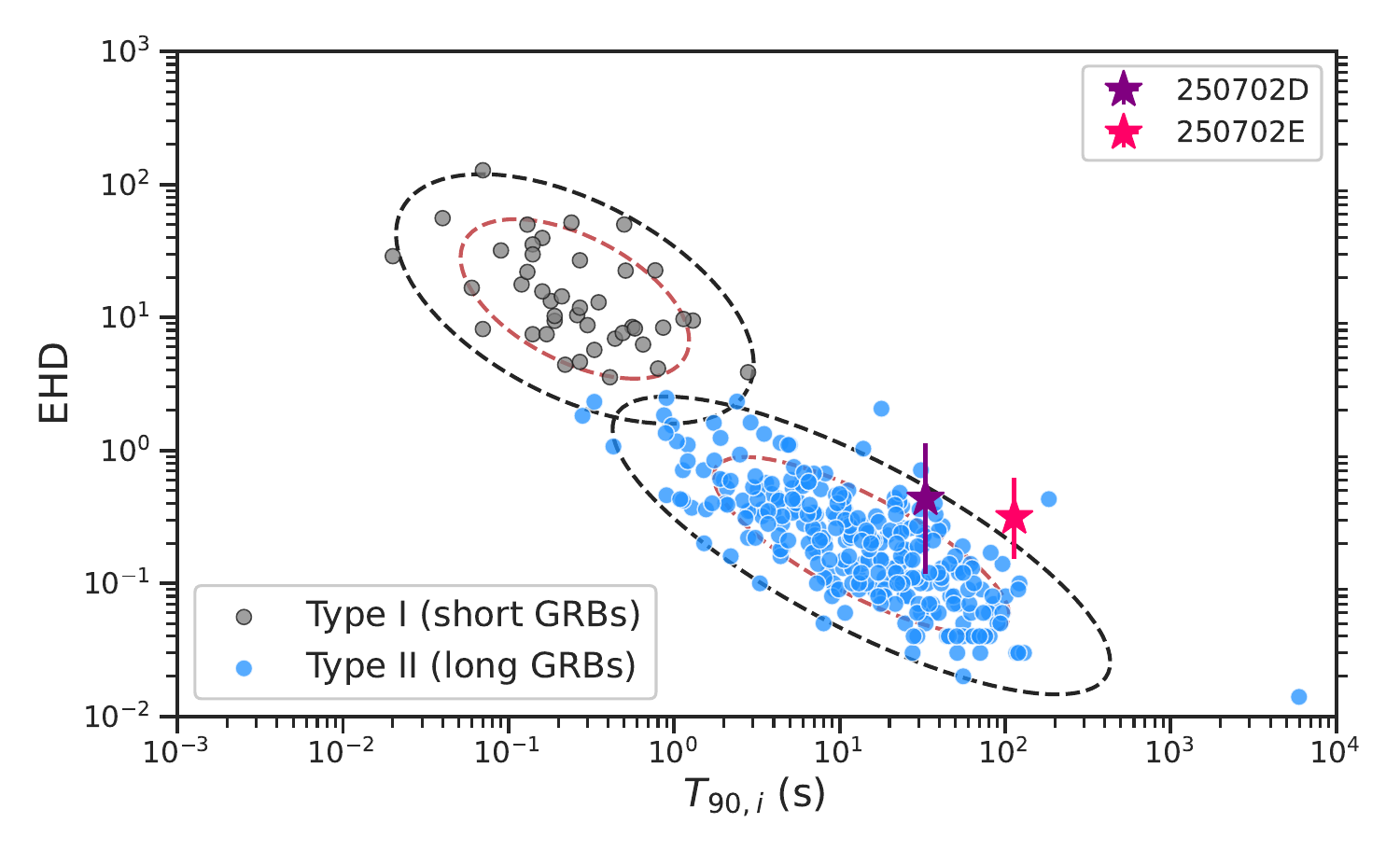}
{\bf g}\includegraphics [width=0.45\columnwidth]{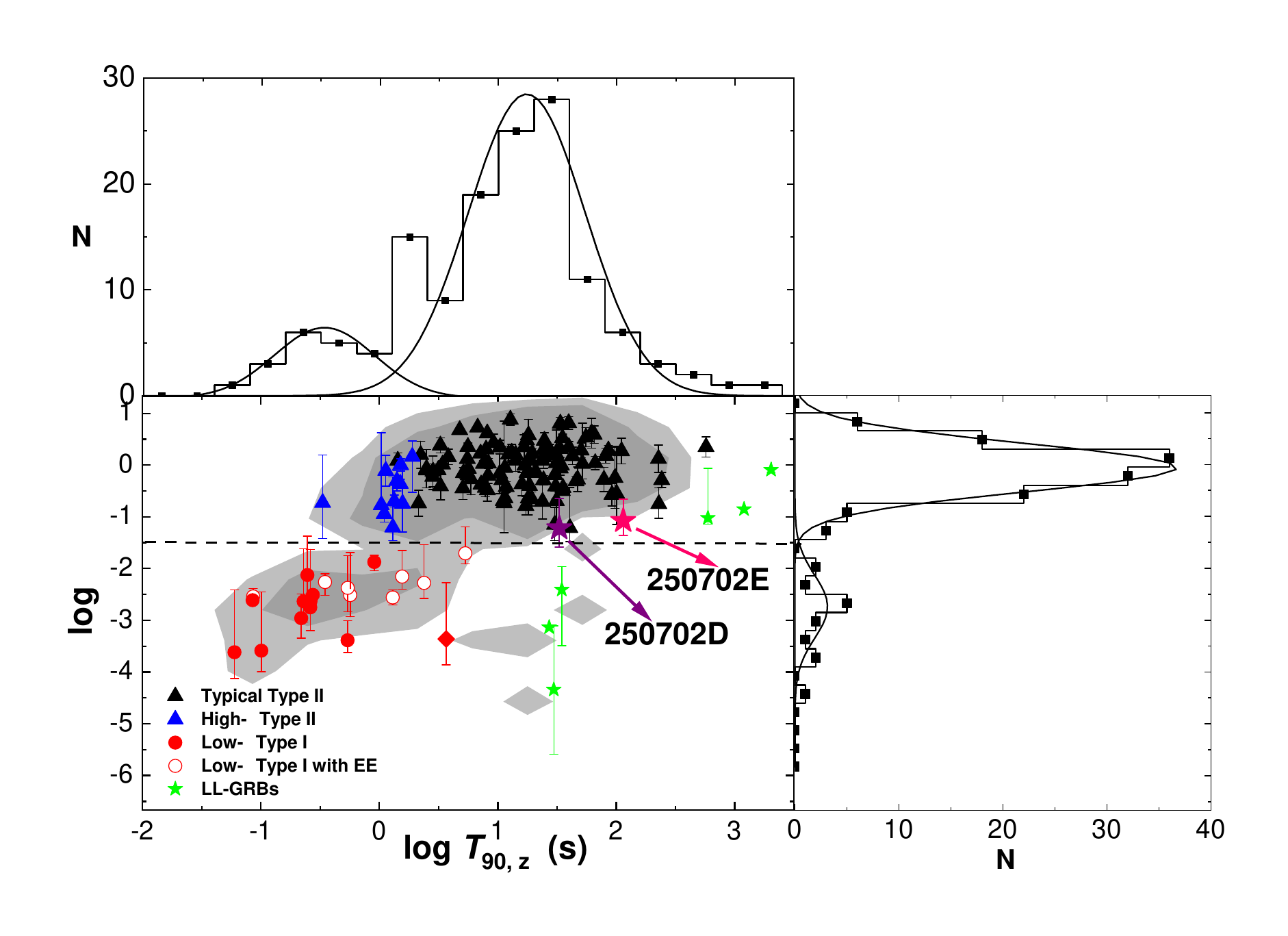}
\caption{{\bfseries The episodes of GRB 250702B in GRB classification scheme.} {\bfseries (a)} Duration/$f(f_{\rm eff})$ diagram. {\bfseries (b)} Duration/hardness ratio diagram. {\bfseries (c)} Duration/MVT diagram. {\bfseries (d)} Amati relation. {\bfseries (e)} Norris relation. {\bfseries (f)} Duration/EHD diagram. {\bfseries (g)} Duration/$\varepsilon$ diagram. The three episodes of GRB 250702B are highlighted by purple, orange and red stars. The traditional distinction between short and long GRBs ($T_{90}$ = 2 s) is represented by a black dashed vertical line. Duration is plotted in the observed frame for {\bfseries a, b, c} and the source frame for {\bfseries f, g}.}
\label{fig:class}
\end{figure*}

We compare the three episodes of GRB 250702B with the empirical distributions of Type I and Type II GRB populations using the classification planes introduced in Section \ref{sec:diagnostics}, the $T_{90}$-$f(f_{\rm eff})$ plane, the $T_{90}$-HR plane, the $T_{90}$-MVT plane, the Amati relation, the Norris relation, the EHD-$T_{90,i}$ plane, and the $\log\varepsilon$-$\log T_{90,z}$ plane (Figure \ref{fig:class}; Table \ref{tab:properties_1}). The purpose of this section is not to assign a final physical origin to each episode, but to establish whether the measurable diagnostics are consistent with a common population.

For D, the measured $T_{90}\sim67.3$ s places it in the long GRB region in the $T_{90}$-HR and $T_{90}$-MVT planes, but its HR and MVT could not be constrained due to its low significance. The spectral lag $\tau_{\rm lag}=-94\pm3$ ms, $f=1.15\pm0.05$ and location of the Norris relation (D uses the absolute value of $\tau_{\rm lag}$ in the Norris relation as in Figure \ref{fig:class}e) are all consistent with the long GRB population. $E_{\rm p}=414^{+672}_{-290}$ keV, which allows D to be occupied on the Amati, EHD-$T_{90,i}$, and $\log\varepsilon$-$\log T_{90,z}$ planes, and falls within the Type II region. However, the large relative uncertainty on $E_{\rm p}$ means that the position of D in these planes is only weakly constrained, and its classification should be regarded as tentative.

For B, $T_{90}\sim116.5$ s, $\rm HR=0.49\pm0.23$, $\rm MVT=7573\pm3833$ ms, $\tau_{\rm lag}=67\pm6$ ms, and $f=1.25\pm0.03$ are all consistent with the long GRB population. Because the time-integrated spectrum of B is best fitted by the PL function and could not constrain the $E_{\rm p}$, then the Amati relation, the EHD and the $\varepsilon$ parameter could not be derived. Therefore, B provides fewer spectral diagnostics than D and E, and its classification relies mainly on temporal and hardness information.

For E, $T_{90}\sim231.2$ s, $\rm HR=1.36\pm0.59$, $\rm MVT=9622\pm5446$ ms, $\tau_{\rm lag}=129\pm3$ ms, and $f=1.24\pm0.03$ are all consistent with the long GRB population as well. The CPL function fit gives $E_{\rm p}=1476^{+1416}_{-732}$ keV, and E is located within the Type II region in all seven classification planes, including the Amati, Norris relations and the EHD-$T_{90,i}$, $\log\varepsilon$-$\log T_{90,z}$ planes. E provides the most complete set of diagnostics among the three episodes, with both temporal and spectral quantities available.

The three episodes do not provide the same level of diagnostic information. This asymmetry means that the classification evidence is not uniform across the three episodes, and the strength of the conclusion depends on which episode is considered. However, the available diagnostics are all consistent with the Type II long GRB population, and none of them shows a cross-classification between Type I and Type II similar to that reported for GRB 160425A in \cite{2026NatAs.tmp..240L}.

We therefore conclude that the measurable diagnostics of the three episodes are overall consistent with the long GRB population, and that this consistency provides the background for a common central engine interpretation. Similar analyses of individual episodes in long GRBs with precursors or extended emission likewise find that the properties of the individual episodes are consistent with those of the long GRB population \citep{2026ApJS..283...47L,2026ApJS..285...33L}. We do not conclude from this section alone that all three episodes require a massive star collapse origin, a more definitive statement needs to be further discussed in Section \ref{sec:Dis}.

\subsection{Interepisode Gaps in the Context of Other GRBs}\label{sec:gaps}

To place the two quiescent time intervals of GRB 250702B in context, we compile a comparison sample of GRBs with measured quiescent time intervals, and add several long-duration GRBs with multiple prompt-emission episodes with distinct quiescent time intervals following the introduction in Section \ref{sec:diagnostics}. For the prompt-emission comparison sample, the quiescent time interval $t_{\rm gap}$ is defined in the same way as for GRB 250702B, namely as the time from the end of one emission episode to the start of the next.

\begin{figure*}
\centering
\includegraphics[angle=0,scale=0.5]{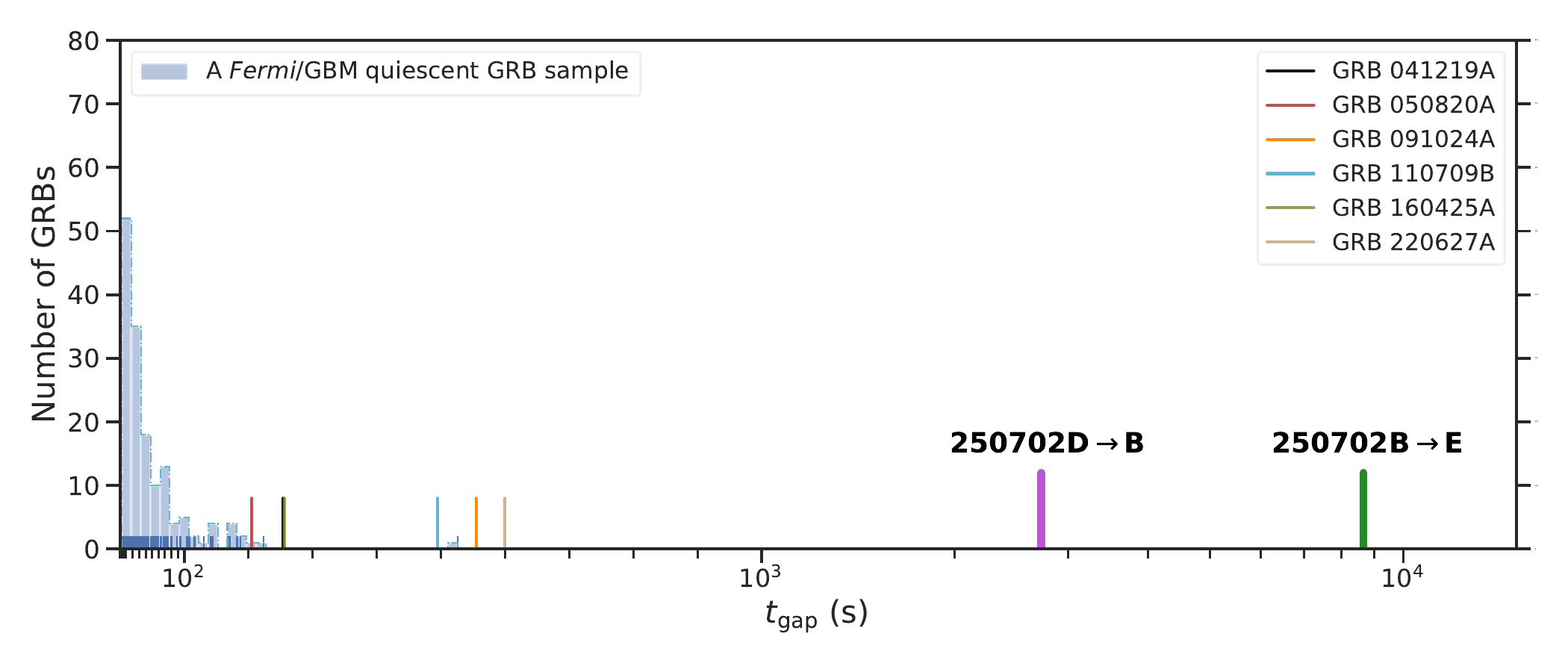}
\caption{Distribution of quiescent time intervals ($t_{\rm gap}$) for a combined prompt-emission sample of 154 GRBs (102 $Fermi$/GBM bursts and 52 $Swift$/BAT bursts) based on data collected from \cite{2018ApJ...862..155L} and \cite{2022ApJ...928..152L}. The $t_{\rm gap}$ of GRB 250702B are significantly longer than other multi-episodes GRBs, reaching the level of $10^3$ s.}
\label{fig:t_gap}
\end{figure*}

Figure \ref{fig:t_gap} shows the distribution of $t_{\rm gap}$ for the comparison sample together with the two quiescent time intervals of GRB 250702B, and the numerical values are listed in Table \ref{tab:t_gap}. The two intervals of GRB 250702B are $t_{\rm gap}^{\rm (D\to B)}\sim2728$ s and $t_{\rm gap}^{\rm (B\to E)}\sim8667$ s. For the comparison sample, the quiescent time intervals span from a few seconds to several hundred seconds, with the longest entries (GRB 091024A $\sim555$ s, GRB 110709B $\sim494$ s, and GRB 220627A $\sim600$ s) all below $10^{3}$ s. These two intervals of GRB~250702B lie at the extreme long-duration end of the selected prompt-emission comparison sample and are the only intervals exceeding $10^3$~s. This statement applies to the sample considered here. A larger and more homogeneous sample, or a more sensitive search for weak emission during the gaps, could reveal longer intervals or additional events in this regime.

X-ray flares provide a complementary context for prolonged or renewed central engine activity. \cite{2014ApJ...781L..19H} discussed a jet precession interpretation for the flare sequence of GRB~130925A. Its last three flares peak at approximately 4950, 7100, and 11200~s after the \textit{Swift}/BAT trigger, giving observer-frame peak-to-peak intervals of approximately 2150 and 4100~s. The increasing flare separations provide a comparability to the growing separation of the prompt-emission episodes in GRB~250702B. Following that interpretation, a changing jet orientation contributes to the observed intermittency, and individual flares do not necessarily indicate separate engine restarts.

\section{Discussion}\label{sec:Dis}

\subsection{Observational Requirements for an Episodic Emission Model}\label{sec:obs_req}

The first observational fact that any model for GRB 250702B must account for is that the event consists of three well separated emission episodes, D, B, and E, rather than a single continuous prompt phase. The three episodes are separated by two quiescent time intervals during which the emission returns to the background level. The quiescent time intervals are $t_{\rm gap}^{\rm (D\to B)}\sim2728$ s and $t_{\rm gap}^{\rm (B\to E)}\sim8667$ s in the observer-frame, corresponding to $\sim1340$ s and $\sim4257$ s in the source frame at $z=1.036$ \citep{2026ApJ...997L...4G}. The two intervals are not equal, the second is about a factor of $3.2$ longer than the first. Any model must therefore explain not only why the emission is split into three episodes, but also why the two intervals differ by such a large factor. Then, the three episodes have durations of $T_{90}\sim67.3$ s, $\sim116.5$ s, and $\sim231.2$ s for D, B, and E, respectively, and a strong contrast between the durations of the episodes and the lengths of the intervals. Therefore, a viable model must be able to produce episodes that are short compared with the intervals separating them, without requiring the emission to be continuously active during the intervals.

Within the measurement uncertainties, all three episodes are consistent with the Type II long GRB population in the classification planes considered in Section \ref{sec:comparison}. In contrast, the fluence and the isotropic-equivalent energy obviously increase from D to E. Summing the energies of the three episodes gives a total isotropic-equivalent energy of approximately $3\times10^{53}\ {\rm erg}$. The event spans more than $10^4$~s, requiring a central engine capable of powering emission over this interval while the observed gamma-ray emission remains undetectable during the gaps.

An applicable model must account for three emission episodes over a time span exceeding $10^4$~s and for two unequal quiescent intervals that are much longer than the episodes themselves. These features may arise either from intrinsic variations in central engine activity or from geometric modulation of a continuously active jet.

\subsection{A Lense--Thirring Precession Model with a Blandford--Znajek Jet}\label{sec:LT_BZ_model}

We consider a model in which the black hole is surrounded by a misaligned accretion disk and the jet is launched by the Blandford--Znajek (BZ) mechanism \citep{1977MNRAS.179..433B}. A misalignment between the angular momentum of the disk and that of the black hole can arise naturally if the collapsing core and the fallback material do not share the same angular momentum axis. In this situation, we adopt a two-zone disk geometry in which the inner disk and the black hole precess jointly about the angular momentum axis of an outer, non-precessing disk (Figure \ref{fig:disk}; \citealp{2010A&A...516A..16L})\footnote{Although \cite{2010A&A...516A..16L} relies on the neutrino model, the proposed inner-outer disk structure is essentially a geometric configuration of the accretion disk. Therefore, we can still assume the existence of such a two-zone disk structure in principle.}. The radius separating the two zones is the critical radius $\bar{r_{\rm p}}=r_{\rm p}/r_{\rm g}$, with $r_{\rm g}=GM_{*}/c^2$, defined as the radius at which the local angular momentum of the inner disk equals that of the black hole. As accretion proceeds, $\bar{r_{\rm p}}$ increases with time. The detailed analysis of $\bar{r_{\rm p}}$ could be seen in Appendix \ref{app:critical radius}.

In the source frame, a typical precession effect in the Kerr metric is the Lense--Thirring precession \citep{1918PhyZ...19..156L}, whose period is given by
\begin{align}
    P_{\rm{LT}}=\frac{\pi G M_* \bar{r_{\rm p}}^3}{a_* c^3},
    \label{eq:LT}
\end{align}
where $M_{*}$ is the mass of the black hole and $a_*$ is the dimensionless spin parameter with a value from 0 to 1. The instantaneous precession period at a given time is not equal to the interval between consecutive episodes. What determines the position of a episode is the cumulative precession phase,
\begin{align}
    \phi(t)=\int_{t_1}^{t}\frac{2\pi}{P_{\rm LT}(t')}\,dt',
    \label{eq:phase}
\end{align}
and the three episodes correspond to $\phi(t_i)/2\pi=(0,1,2)$\footnote{In the source frame, the black hole masses and spins corresponding to the peak times $t_i$ are $M_{*,i}$ and $a_{*,i}$. \label{fn:t1,t2,t3}}.
To avoid artificial segmentation of the precession period, we adopt a continuous and positive disk thickness law,
\begin{equation}
    \frac{H}{R}=h_0\left(\frac{M_*}{M_{*,1}}\right)^n,
    \label{eq:H/R}
\end{equation}
where $h_0$ and $n$ are determined by requiring that the cumulative precession phase advances by exactly one full cycle between consecutive episodes. This parameterization is motivated by the standard thin-disk relation $H/R = v_s/v_\varphi$ \citep{1973A&A....24..337S}, and its power-law dependence on the black hole mass follows the disk structure scaling discussed in \cite{2017ApJ...849...47L}. However, we emphasize that the power-law evolution and its amplitude are constrained by the integral phase closure condition, rather than being an independent prediction of the thin-disk equations.

The jet is powered by the BZ mechanism. We adopt the magnetic BZ model of \cite{2017ApJ...849...47L}, in which the magnetic field strength is set by the balance between magnetic pressure and the ram pressure of the innermost accretion flow \citep{2017ApJ...849...47L,2000PhR...325...83L,2000PhRvD..61h4016L},
\begin{align}
    L_{\rm BZ}=9\times10^{53} {a_*}^2 X(a_*) \dot{m}_*\ \rm erg\ s^{-1},
    \label{eq:BZ}
\end{align}
where
\begin{equation}
    \begin{gathered}
        X(a_*)=\frac{F(a_*)}{(1+\sqrt{1-{a_*}^2})^2},\\
        F(a_*)=\frac{1+q^{2}}{q^{2}}\left[\left(q+\frac{1}{q}\right)\arctan q-1\right],\\
        q=\frac{a_*}{1+\sqrt{1-{a_*}^2}}.
    \end{gathered}
    \label{eq:X,F,q}
\end{equation}
where ${\dot{m}}_* \equiv {\dot{M}}_*/M_{\odot}$, is the accretion rate of the central engine. The intrinsic isotropic-equivalent gamma-ray luminosity, defined as the luminosity when the jet points exactly toward the observer, is related to the BZ power by
\begin{align}
    L_{\gamma,\rm iso}^{\rm int}=\eta_{\gamma}\frac{2L_{\rm BZ}}{{\theta_{\rm jet}}^2},
    \label{eq:BZ-L}
\end{align}
where $\eta_{\gamma}$ is the radiative efficiency of converting jet power into gamma-ray radiation \citep{2004ApJ...613..477L,2021ApJ...909L...3Z} and $\theta_{\rm jet}$ is the jet opening angle\footnote{The intrinsic luminosity $L_{\gamma,\rm iso}^{\rm int}$ is defined as the luminosity when the jet is exactly pointing toward the observer.}. The observed luminosity is then
\begin{align}
    L_{\gamma,\rm p,iso}=L_{\gamma,\rm iso}^{\rm obs}(t)=V(t)L_{\gamma,\rm iso}^{\rm int}(t),
    \label{eq:visibility}
\end{align}
where $V(t)$ describes the modulation of the observed luminosity by the changing viewing angle.

The visibility function is determined by the angle between the precessing jet axis and the observer's line of sight. We adopt a precession cone with a constant half-opening angle $\theta_p$ and a fixed outer disk axis. The observer direction makes a fixed angle $\theta_v$ with that axis. The instantaneous angle between the jet axis and the observer is
\begin{equation}
    \cos\theta_{\rm obs}=\cos\theta_{\rm p} \cos\theta_{\rm v}+\sin\theta_{\rm p} \sin\theta_{\rm v} \cos\phi,
    \label{eq:thetaobs}
\end{equation}
where $\phi$ is the cumulative precession phase from Equation \ref{eq:phase}. We adopt a smooth top-hat visibility function
\begin{equation}
    V(t)=\left[1+\exp\left(\frac{\theta_{\rm obs}-\theta_{\rm jet}} {\Delta \theta}\right)\right]^{-1},
    \label{eq:V}
\end{equation}
with edge width $\Delta \theta$. This visibility function is a phenomenological geometric window. A complete relativistic Doppler radiation transfer calculation, including the jet angular structure and viewing angle effects discussed by \cite{2020MNRAS.491.3343G} and \cite{2015MNRAS.450.3549S}, would be needed to replace it, which is beyond the scope of this work.

The black hole mass and spin evolve according to
\begin{align}
    \frac{d(M_*c^2)}{dt}=E_{\rm ms} \dot m_* c^2-L_{\rm BZ}
    \label{eq:mass}
\end{align}
\begin{align}
    \frac{dJ_*}{dt}=l_{\rm ms} \dot m_* - T_{\rm BZ}
    \label{eq:spin}
\end{align}
\begin{equation}
    \begin{gathered}
        T_{\rm BZ}=\frac{L_{\rm BZ}} {0.5\Omega_{\rm H}},\\
        \Omega_{\rm H}=\frac{a_* c^{3}} {2GM_* (1+\sqrt{1-{a_*}^{2}})},
    \end{gathered}
    \label{eq:torque}
\end{equation}
where $E_{\rm ms}$ and $l_{\rm ms}$ are the specific energy and angular momentum at the ISCO \citep{2017ApJ...849...47L}. The accretion rate of the black hole $\dot{m}_*$, is related to the outer disk supply rate $\dot{m}_{\rm supply}$, through the disk wind correction. Following the parameterized wind prescription of \cite{2017ApJ...849...47L}, we write
\begin{align}
    \dot{m}_*=f_{\rm tr} \left(\frac{r_{\rm ISCO}} {r_{\rm out}}\right)^s \dot{m}_{\rm supply},
    \label{eq:wind}
\end{align}
where $f_{\rm tr}$ is the transmission coefficient outside the wind region, $s$ is the wind index, and $r_{\rm out}$ is the outer disk radius. This prescription assumes that a fraction of the outer disk supply is lost to a wind before reaching the black hole. Evaluating the ISCO radius from the Kerr metric \citep{1972ApJ...178..347B,1973blho.conf..343N} gives the initial transmission fraction, which depends on the adopted initial spin.

It is useful to distinguish three categories of quantities in this model. The observational inputs are the three peak times of the episodes, which enter through the phase closure condition $\phi(t_i)/2\pi=(0,1,2)$, and the three peak luminosities, which are used to initialize the outer disk supply rate $\dot{m}_{\rm supply}$ at the three peak times. The fixed parameters are the initial black hole mass $M_{*,1}$, the initial spin $a_{*,1}$, the jet opening angle $\theta_{\rm jet}$, the radiative efficiency $\eta_{\gamma}$, the viscosity parameter $\alpha_{\rm vis}$, the precession cone half-opening angle $\theta_{\rm p}$, the observer polar angle $\theta_{\rm v}$, and the edge width $\Delta \theta$. The quantities to be determined by the fitting procedure are the disk thickness parameters $h_{0}$ and $n$, the evolution of the black hole mass $M_{*}$ and spin $a_{*}$, the effective precession radius $\bar{r_{\rm p}}(t)$, the instantaneous precession period $P_{\rm LT}(t)$, the cumulative phase $\phi(t)$, and the visibility function $V(t)$. The outer disk supply rate $\dot{m}_{\rm supply}(t)$ is obtained by inverting the three peak luminosities, and is therefore an observationally anchored input rather than a forward prediction.

Finally, we note that the model is formulated without assuming a specific progenitor. The two-zone disk geometry requires only that the black hole and the inner disk are misaligned with respect to the outer disk, which can arise in any scenario where the collapsing core and the fallback material have different angular momentum axes. The suggestion that the progenitor is a massive supergiant star with a large envelope is discussed in Section \ref{sec:model_assessment} as a possible interpretation of the long duration and the large energy budget, rather than as a premise of the model itself.

\subsection{Constraints from Episode Timing and Luminosity}\label{sec:timing_constraints}

The connection between the observed episodes and the precession model is made through the cumulative precession phase defined in Equation \ref{eq:phase}. In the source frame, the peak luminosities of D, B, and E correspond to peak times of $t_{1}\approx T_{0}-25$ s, $t_{2}\approx T_{0}+1387$ s, and $t_{3}\approx T_{0}+5742$ s, so that the two peak-to-peak time intervals $\Delta t_{\rm peak}$ are $\sim1412$ s and $\sim4355$ s. We assume that the three episodes correspond to $\phi(t_i)/2\pi=(0,1,2)$, the cumulative precession phase advances by exactly one full cycle between consecutive episodes. We do not require the instantaneous precession period to be constant, but it does require the phase advance to be monotonic and to accumulate exactly one cycle between the peak times.

Given this phase closure condition, the evolution of the precession period is inferred from the model rather than measured directly. The instantaneous precession period at a given time depends on the black hole mass $M_*$, the spin $a_*$, and the effective precession radius $\bar{r_{\rm p}}$ according to Equation \ref{eq:LT}. The evolution of these quantities is determined by the coupled equations of mass and spin evolution (Equations \ref{eq:mass} and \ref{eq:spin}) and by the disk thickness law of Equation \ref{eq:H/R}. The disk thickness parameters $h_{0}$ and $n$ are fixed by the requirement that the cumulative phase satisfies the closure condition at the three peak times. The inferred period evolution therefore depends on the assumed disk thickness law, on the assumed wind prescription, and on the fixed parameters listed in Section \ref{sec:LT_BZ_model}.

We use Equations \ref{eq:BZ-L} and \ref{eq:visibility}, the intrinsic isotropic-equivalent luminosity at each peak is related to the BZ power, which in turn depends on the accretion rate onto the black hole (Equation \ref{eq:BZ}). We therefore adopt a jet precession cone with half-opening angle $\theta_{\rm p}=1.5^{\circ}$, an observer direction making an angle $\theta_{\rm v}=2.1390^{\circ}$ with the angular momentum axis of the outer disk, and an edge width $\Delta\theta=0.04^{\circ}$ (narrow enough that the emission returns to the background level during the quiescent intervals, while still producing smooth, well sampled peaks). These geometric parameters are not directly constrained by the current data, and are adopted as fiducial values that reproduce the observed peak luminosities and the quiescent interval upper limits. The same time-independent geometry is used for all three episodes. With these values, the phase aligned visibility at the three peaks is $V(t_i)=0.03$ (Equations \ref{eq:thetaobs} and \ref{eq:V}), which is a consequence of the geometric mismatch between the jet axis and the observer direction, rather than an independent input parameter. The intrinsic isotropic-equivalent luminosity $L_{\gamma,\rm iso}^{\rm int}$ at each peak time is therefore obtained from the observed peak luminosity, and it is used to invert the outer disk supply rate through Equations \ref{eq:BZ-L} and \ref{eq:BZ}.

The conversion between the outer disk supply rate and the accretion rate onto the black hole depends on the disk wind prescription of Equation \ref{eq:wind}. We adopt $f_{\rm tr}=1$, $s=0.5$, and $r_{\rm out}=1000\ r_{\rm g}$, following the parameterized wind prescription of \cite{2017ApJ...849...47L}. For the adopted initial spin $a_{*,1}\sim0.87$ \citep{2017ApJ...849...47L}, the ISCO radius is $r_{\rm ISCO}=2.513\ r_{\rm g}$ \citep{1972ApJ...178..347B,1973blho.conf..343N}, so that the initial transmission fraction is $f_{\rm wind}\approx0.0501$, about $5\%$ of the outer disk supply reaches the black hole while the remainder is lost to the wind in this parameterized model\footnote{The wind parameters $f_{\rm tr}$, $s$, and $r_{\rm out}$ are not derived from first principles. Physically, $f_{\rm tr}$ represents the fraction of the outer disk supply that survives the wind region and reaches the black hole, $s$ controls how strongly the wind removes mass before it reaches the innermost region, and $r_{\rm out}$ sets the outer boundary beyond which the supply is assumed to be unaffected by the wind. We adopt $f_{\rm tr}=1$, $s=0.5$, and $r_{\rm out}=1000r_{\rm g}$ as fiducial values. The choice $s=0.5$ is motivated by the standard advection-dominated accretion flow (ADAF) wind scaling \citep{1994ApJ...428L..13N,2017ApJ...849...47L}, and $r_{\rm out}=1000r_{\rm g}$ is large enough that the wind operates over an extended radial range while remaining well outside the innermost region that determines the BZ power.}. 

The viscosity parameter $\alpha_{\rm vis}$ enters the model through the relation between the effective precession radius and the disk thickness, as described in Appendix \ref{app:critical radius}. We adopt $\alpha_{\rm vis}\sim0.05$, which is within the range commonly used for GRB collapsar disks \citep{1999ApJ...524..262M,2017ApJ...849...47L}. Because the viscous transport delay is not included in the present treatment, $\alpha_{\rm vis}$ does not introduce a time delay between the outer disk supply and the accretion onto the black hole. Instead, it rescales $H/R$ for a given effective precession radius, while leaving the precession period $P_{\rm LT}$ and the accretion rate $\dot{m}_{*}$ essentially unchanged.

The supply rate is defined only at the three peak times by the inversion procedure. To evolve the model between the peak times, we connect the three supply rate nodes by piecewise cubic Hermite interpolation (PCHIP) and hold the supply rate constant after the third peak time. This choice is a smooth interpolation of the three observationally anchored values, and is not a prediction of the accretion history during the quiescent time intervals. The physical accretion history during the gaps is not constrained by the present data, and the interpolation should be regarded as a working assumption that allows the model to evolve continuously. A more physical treatment would require a forward model of the fallback accretion rate from a specific progenitor, which is beyond the scope of this work.

Following the procedure described above, we set $M_{*,1}\sim3\ M_{\odot}$ and $a_{*,1}\sim\ 0.87$ \citep{2017ApJ...849...47L}, $\eta_{\gamma}\sim0.2$ and $\theta_{\rm{jet}} \approx 0.5^\circ$ from \cite{2026ApJ...997L...4G}. The phase closure condition then determines $h_{0}=0.04263$ and $n=2.34564$. With these values, the black hole mass $M_*$ increases by $\sim0.798\ M_\odot$. The accretion rate $\dot m_*$ decreases gradually from $2.47\times10^{-4}$ to $1.83\times10^{-4}\ M_\odot\ {\rm s}^{-1}$, while the critical radius $\bar{r_p}$ increases from $\sim255$ to $\sim514$ and the spin parameter $a_*$ decreases slowly to $0.8654$. The instantaneous precession periods $P_{\rm LT}$ at the three peaks are $\sim882$, $2243$, and $9230$~s. These values are summarized in Table \ref{tab:physical}. The evolution of the corresponding quantities is shown in Appendix \ref{app:model evolution}.

\subsection{Model Assessment and Progenitor Implications}\label{sec:model_assessment}

The Lense--Thirring precession period of Equation \ref{eq:LT} depends on the black hole mass $M_{*}$, the spin $a_{*}$, and the effective precession radius $\bar{r_{\rm p}}$. In the solution of Section \ref{sec:timing_constraints}, the mass increases modestly over the three episodes, the spin decreases slowly, and $\bar{r_{\rm p}}$ increases from $\sim255$ to $\sim514$. These are consistent with the phase closure condition adopted in Section \ref{sec:timing_constraints}, and it does not require any abrupt change in the black hole or in the disk geometry. The model therefore provides a self consistent description of the precession period evolution within the assumed disk thickness law.

The disk thickness ratio $H/R$ increases from $\sim0.043$ at the first peak time to $\sim0.074$ at the third peak time, remaining within the thin disk regime. The accretion rate $\dot{m}_*$ gradually decreases, and the total mass supplied to the outer disk over the three episodes is on the order of tens of solar masses in the parameterized wind model. This is a substantial mass budget and is one of the main constraints that the model places on the progenitor. The long duration of the event, exceeding $10^{4}$ s, is naturally accommodated by the fallback accretion timescale of a massive envelope, but it also requires that the central engine remains active over this period while the emission appears only during the three episodes. We satisfy this requirement through the visibility function rather than through repeated accretion episodes, but the underlying accretion history during the gaps is not constrained by the present data.

The disk thickness parameters $h_{0}$ and $n$ are fixed by the phase closure condition, and a different disk thickness law would change the inferred period evolution. The viscosity parameter $\alpha_{\rm vis}$ enters only through the relation between the effective precession radius and the disk thickness, and does not introduce a transport time delay in the present treatment. Changing $\alpha_{\rm vis}$ rescales $H/R$ while leaving the precession period $P_{\rm LT}$ and the accretion rate $\dot{m}_*$ essentially unchanged. The disk wind parameters $f_{\rm tr}$, $s$, and $r_{\rm out}$ control the conversion between the outer disk supply rate $\dot{m}_{\rm supply}$ and the accretion rate onto the black hole, and therefore affect the inferred supply rate but not the $\dot{m}_{*}$ that drives the BZ power. The visibility parameters $\theta_{\rm p}$, $\theta_{\rm v}$, and $\Delta \theta$ are not directly constrained by the current data, and they set the value of $V(t_i)$ and hence the intrinsic luminosity $L_{\gamma,\rm iso}^{\rm int}$ required at each peak time. The precession cone angle depends on the angular momentum of the outer disk and that of the black hole-inner disk system, together with their coupling torques. Fallback, accretion, and disk wind could modify this angular momentum configuration. Over the modeled time interval, we assume that these processes do not appreciably alter the cone angle or outer disk axis. We therefore adopt the fixed angle approximation described in Sections \ref{sec:LT_BZ_model} and \ref{sec:timing_constraints}. The interpretation of later prompt-emission is identically conditional on the assumed stability of the precession geometry. Finally, $M_{*,1}$, $a_{*,1}$ and the radiative efficiency $\eta_{\gamma}$ are adopted as fiducial values, and a different choice would change the absolute scale of the inferred accretion rate. The solution should therefore be regarded as one self consistent configuration within a broader parameter space, rather than a unique determination of the model parameters.

The precession interpretation we propose in this work could be compared with the precessing structured-jet model of \cite{2025ApJ...995L...2A} for the same event. Both models identify a Lense--Thirring clock and an off-axis structured jet as the origin of the episodic emission. But, \cite{2025ApJ...995L...2A} identifies the observed base spacing of $\sim2825$ s with the precession period itself and interprets the longer separation between the second and third episodes as a near-integer multiple of this period, so that some periods are missed. In this work, the peak-to-peak time intervals are not equated with the instantaneous precession period, we require the cumulative precession phase advanced by exactly one full cycle between consecutive episodes, and no missed periods are allowed. Therefore, the instantaneous period evolves from $\sim882$ s to $\sim9230$ s across the three episodes, and it is not equal to either of the two peak-to-peak time intervals.

The two models also differ in the adopted disk structure and in the role assigned to the observational inputs. \cite{2025ApJ...995L...2A} considers a geometrically thick torus with $H/R \sim 0.1-0.2$, in which the outer working annulus at $\sim 250-300$ undergoes quasi-rigid Lense--Thirring precession, and the observed period is used to infer this radius for a fiducial black hole mass of $6\ M_{\odot}$. In our model, the precession radius is the critical radius of a two-zone disk with a continuous thickness law, and it increases as the black hole accretes. The disk remains in the thin disk regime throughout.

Within these constraints, the long duration of the event, large energy budget, and the substantial mass supply required by the disk wind model all point to a progenitor with an extended envelope and a prolonged fallback accretion phase. A massive supergiant star with a low metallicity envelope (e.g., a massive red supergiant) can naturally provide both the long accretion timescale and the large mass reservoir. In contrast, a compact progenitor would have difficulty supplying the required mass over such a long period without an additional source of accreting material. The present analysis therefore favors a massive envelope progenitor, but does not uniquely identify one. The host galaxy properties reported by \citet{2026ApJ...997L...4G} and \citet{2025ApJ...994L..46C}, an extremely massive and dust rich galaxy with an off-nuclear GRB location and high line of sight extinction, are consistent with the presence of a metal-poor star-forming region away from the galaxy center, but they do not by themselves establish the nature of the progenitor. We note that \citet{2025ApJ...995L...2A} adopts a progenitor-agnostic stance and shows that both a micro tidal disruption event and a black hole spiraling into a helium star envelope can supply the required ingredients, while a white dwarf intermediate mass black hole tidal disruption is disfavored.

We emphasize that the model in this work demonstrates that the observed episode timing and peak luminosities are consistent with a precessing jet interpretation in which the three episodes correspond to successive phase aligned visibility windows, and that the required accretion rate and mass supply can be accommodated by a massive envelope progenitor. However, it does not demonstrate that jet precession is the correct interpretation, since the same timing could in principle arise from intrinsic variations of the central engine activity. Nor does it exclude a compact progenitor if an additional mass reservoir is present, and the present data alone cannot fix the disk thickness law or the disk wind parameters. The model also cannot be distinguished from the precession scenario of \citet{2025ApJ...995L...2A} on the basis of the episode timing alone, because both reproduce the observed intervals within their respective assumptions. The progenitor discussion should therefore be read as a statement about the energy and mass requirements that the model imposes, rather than as a direct identification of the progenitor.

\section{Conclusions}\label{sec:Con}

We have analyzed the three Fermi/GBM-triggered episodes (D, B, and E) of GRB 250702B. Their $T_{90}$ durations are 67.3, 116.5, and 231.2 s, and the available diagnostics are broadly consistent with the long GRB population. However, the classification is not equally well constrained for all three episodes: the hardness ratio and MVT of D are unconstrained, and the spectral peak energy of B cannot be determined. The two observer-frame quiescent intervals, $\sim2728$ and $\sim8667$~s, are longer than those of all other events in the selected prompt-emission comparison sample. The fluence and isotropic-equivalent energy increase from D to E, whereas the peak luminosities remain comparable. The summed isotropic-equivalent energy is $\sim 3\times10^{53}$ erg. Together with the activity spanning more than $10^4$ s, these properties establish the unusually prolonged, episodic prompt-emission of GRB 250702B, consistent with its classification as an ultra-long GRB.

We have explored a Lense--Thirring precession model in which the black hole and inner accretion disk precess together relative to a misaligned outer disk, powering a jet through the Blandford--Znajek mechanism. We associate the three episode peaks with successive precession cycles, requiring a cumulative phase advance of $2\pi$ between adjacent peaks. The corresponding source-frame peak-to-peak intervals are $\sim 1412$ and $\sim 4355$ s. A fiducial solution yields instantaneous precession periods of $\sim 882$, $\sim 2243$, and $\sim 9230$ s at the three peaks, while the central engine accretion rate decreases smoothly from $2.47\times10^{-4}$ to $1.83\times10^{-4}\ M_\odot\ {\rm s}^{-1}$. Under the adopted disk wind prescription, the total mass supplied to the outer disk is of order tens of solar masses. In this solution, the separated episodes arise from phase-dependent jet visibility without requiring distinct accretion episodes. An extended stellar envelope, such as that of a massive supergiant, could provide the required mass reservoir.

This solution should be regarded as a conditional model configuration rather than a unique determination of the central engine or progenitor. The accretion-rate nodes are inferred from the observed peak luminosities, the disk-thickness parameters are determined by the phase-closure condition, and the accretion history between the episodes is interpolated. The adopted wind and viewing geometry parameters are not independently constrained, and the calculation does not include viscous transport delays or a full relativistic radiation-transfer treatment. Thus, although jet
precession can accommodate the observed episode timing and peak luminosities, the present data do not establish it as the unique explanation. Intrinsic variations of the central engine and
alternative precession configurations remain possible. Likewise, a massive, low-metallicity supergiant is one possible progenitor, but a compact progenitor with an additional mass reservoir cannot be excluded.

\begin{acknowledgments}

We thank the anonymous referee for valuable comments and suggestions that improved this manuscript. We acknowledge the use of public data from the Fermi Science Support Center, \emph{Swift} Science Data Centre, and GCN circulars. We thank Yu~Wang, Bing~Zhang and Yun-Feng~Wei for many useful discussions. This work is supported by the National Natural Science Foundation of China (grant No. 12588101) and the Ningbo Science and Technology Bureau (program grant No. 2024DJRC010009). L.L. further acknowledges support from the Yongjiang Talent Programme (grant number 2025A-351-G). W.H.L. acknowledges support from the National Natural Science Foundation of China (grant No. 12473012). This research has made use of the High Energy Astrophysics Science Archive Research Center (HEASARC) Online Service at the NASA/Goddard Space Flight Center (GSFC). The computations were supported by the high performance computing center at Ningbo University.

\end{acknowledgments}

\vspace{15mm}
\facilities{{\it Fermi}}
\software{
{\tt 3ML} \citep{Vianello2015}, 
{\tt matplotlib} \citep{Hunter2007}, 
{\tt NumPy} \citep{Harris2020,Walt2011}, 
{\tt SciPy} \citep{Virtanen2020}, 
{\tt $lmfit$} \citep{Newville2016}, 
{\tt astropy} \citep{AstropyCollaboration2013},
{\tt pandas} \citep{Reback2022},
{\tt emcee} \citep{2013PASP..125..306F},
{\tt seaborn} \citep{Waskom2017}}

\clearpage
\begin{table*}[h]
\centering
\caption{Properties of the Individual Episodes of GRB 250702B}
\label{tab:properties_1}
\setlength{\tabcolsep}{4pt}
\renewcommand{\arraystretch}{1.2}
\setlength{\extrarowheight}{0.5em}
\begin{tabular}{l|l|l|l}
\hline
Characteristic & 250702D & 250702B &  250702E \\
\hline
Time interval $[t_1 \sim t_2]$ & [-60 $\sim$ 15] s & [2743 $\sim$ 2874] s & [11541 $\sim$ 11794] s \\
Duration (10-1000 keV) & 67.3 s & 116.5 s & 231.2 s \\
Hardness ratio $\left[\frac{50-300\ \mathrm{keV}}{10-50\ \mathrm{keV}}\right]$ & Unconstrained (2.68$\pm$3.88) & 0.49$\pm$0.23 & 1.36$\pm$0.59 \\
Minimum variability timescale (MVT) & Unconstrained (3893$\pm$4239 ms) & 7573$\pm$3833 ms & 9622$\pm$5446 ms \\
Spectral lag [100-300 keV $\sim$ 25-50 keV] & -94$\pm$3 ms & 67$\pm$6 ms & 129$\pm$3 ms \\
Amplitude parameter [$f$] & 1.15$\pm$0.05 & 1.25$\pm$0.03 & 1.24$\pm$0.03 \\
Spectral photon index [$\alpha$] & -0.60$^{+0.41}_{-0.40}$ & -1.72$^{+0.06}_{-0.06}$ & -1.05$^{+0.09}_{-0.09}$ \\
Spectral peak energy [$E_{\mathrm{p}}$] & 414$^{+672}_{-290}$ keV &  & 1476$^{+1416}_{-732}$ keV \\
Fluence [$S_\gamma$] & $(7.2^{+2.8}_{-3.8})\times10^{-6}$ erg cm$^{-2}$ & $(2.6^{+0.4}_{-0.3})\times10^{-5}$ erg cm$^{-2}$ & $(8.2^{+1.6}_{-2.6})\times10^{-5}$ erg cm$^{-2}$ \\
Peak luminosity [$L_{\gamma,\mathrm{p,iso}}$] & $(1.0^{+0.2}_{-0.2})\times10^{52}$ erg s$^{-1}$ & $(7.7^{+1.3}_{-1.1})\times10^{51}$ erg s$^{-1}$ & $(7.2^{+2.2}_{-2.4})\times10^{51}$ erg s$^{-1}$ \\
Isotropic energy [$E_{\gamma,\mathrm{iso}}$] & $(2.1^{+0.8}_{-1.1})\times10^{52}$ erg & $(7.7^{+1.2}_{-0.9})\times10^{52}$ erg & $(2.4^{+0.5}_{-0.8})\times10^{53}$ erg \\
$\varepsilon$-parameter [$E_{\gamma,\rm iso,52}/E_{\rm p,z,2}^{5/3}$] & 0.06$^{+0.16}_{-0.08}$ &  & 0.08$^{+0.13}_{-0.07}$ \\
EHD-parameter [$E_{\mathrm{p,z,2}} E_{\mathrm{iso,51}}^{-0.4} T_{90,i}^{-0.5}$] & 0.43$^{+0.71}_{-0.32}$ &  & 0.32$^{+0.30}_{-0.16}$ \\
Amati relation [$E_{\mathrm{p,z}} \propto E_{\gamma,\mathrm{iso}}$] & On the relation &  & On the relation \\
Norris relation [$L_{\gamma,\mathrm{p,iso}} \propto \tau^{-1.14}$] & On the relation & On the relation & On the relation \\
\hline
\end{tabular}
\end{table*}

\clearpage
\begin{table*}[t]
\centering
\caption{Prompt-emission Gaps and X-ray Flare Intervals in Selected GRBs}
\label{tab:t_gap}
\setlength{\tabcolsep}{8pt}
\setlength{\extrarowheight}{0.5em}
\begin{tabular}{c|cccc}
\hline
GRB & $z$ & Time measure & Time interval (s) & Reference \\
\hline
\multicolumn{5}{c}{Prompt-emission gaps} \\
\hline
GRB 041219A & -- & $t_{\rm gap}$ & $\sim 254$ & \cite{2005Natur.435..178V} \\
GRB 050820A & $2.612$ & $t_{\rm gap}$ & $\sim 205$ & \cite{2006ApJ...652..490C} \\
GRB 091024A & $1.092$ & $t_{\rm gap}$ & $\sim 555$ & \cite{2013ApJ...778...54V} \\
GRB 110709B & -- & $t_{\rm gap}$ & $\sim 494$ & \cite{2012ApJ...748..132Z} \\
GRB 160425A & $0.555$ & $t_{\rm gap}$ & $\sim 256$ & \cite{2026NatAs.tmp..240L} \\
GRB 220627A & $3.084$ & $t_{\rm gap}$ & $\sim 600$ & {\catcode`\&=12 \cite{2023A&A...677A..32D}} \\
\hline
$\rm GRB\ 250702D\rightarrow B$ & $1.036$ & $t_{\rm gap}$ & $\sim 2728$ & This work \\
$\rm GRB\ 250702B\rightarrow E$ & $1.036$ & $t_{\rm gap}$ & $\sim 8667$ & This work \\
\hline
\multicolumn{5}{c}{X-ray flare comparison} \\
\hline
GRB 130925A & $0.347$ & $\Delta t_{\rm p}$ & $\sim 2150,\, \sim 4100$ & \cite{2014ApJ...781L..19H} \\
\hline
\end{tabular}
\tablecomments{All time intervals are given in the observer-frame. For prompt-emission, $t_{\rm gap}$ is defined in the same way as for GRB~250702B. For GRB~130925A, $\Delta t_{\rm p}$ denotes the time intervals between the last three X-ray flare peaks, located at approximately 4950, 7100, and 11200~s after the \textit{Swift}/BAT trigger. These flare time intervals are included for contextual comparison, not part of the prompt gap distribution in Figure \ref{fig:t_gap}. A dash indicates that no redshift is adopted for that event.}
\end{table*}

\clearpage
\begin{table*}[t]
\centering
\caption{Black Hole Accretion and Jet Precession Properties at the Three Peak Times}
\label{tab:physical}
\setlength{\tabcolsep}{8pt}
\setlength{\extrarowheight}{0.5em}
\begin{tabular}{l|l|l|l}
\hline
Parameters & D ($t_1$) & B ($t_2$) & E ($t_3$) \\
\hline
Time $t$ (s) & $T_0-25$ & $T_0+1387$ & $T_0+5742$ \\
BZ jet power $L_{\rm BZ}$ (erg s$^{-1}$) & $6.35\times10^{49}$ & $4.89\times10^{49}$ & $4.57\times10^{49}$ \\
Outer disk supply rate $\dot m_{\rm supply}$ ($M_\odot\ {\rm s}^{-1}$)& $4.93\times10^{-3}$ & $3.84\times10^{-3}$ & $3.62\times10^{-3}$ \\
Black hole accretion rate $\dot m_*$ ($M_\odot\ {\rm s}^{-1}$)& $2.47\times10^{-4}$ & $1.93\times10^{-4}$ & $1.83\times10^{-4}$ \\
Black hole mass $M_*$ ($M_{\odot}$) & 3.000 & 3.217 & 3.798 \\
Dimensionless spin parameter $a_*$ & 0.8700 & 0.8677 & 0.8654 \\
Precession period $P_{\rm LT}$ (s) & 882 & 2243 & 9230 \\
Critical radius $\bar{r_{\rm p}}$ ($r_{\rm{g}}$) & 255 & 339 & 514 \\
Disk half-thickness ratio $H/R$ & 0.0426 & 0.0502 & 0.0741 \\
\hline
\end{tabular}
\tablecomments{We set the initial conditions as $a_{*,1} \approx 0.87$ and $M_{*,1} \approx 3\ M_{\odot}$, with $\alpha_{\rm vis} \approx 0.05$, $\theta_{\rm{jet}} \approx 0.5^\circ$, and $\eta_{\gamma} \approx 0.2$. The supply rate nodes are obtained through the inversion of the target peak luminosity, while the disk thickness parameters $h_0 = 0.04263$ and $n = 2.34564$ are determined by the integral phase closure condition.}
\end{table*}

\clearpage

\clearpage

\clearpage
\begin{figure*}
\centering
\includegraphics[angle=0,scale=0.3]{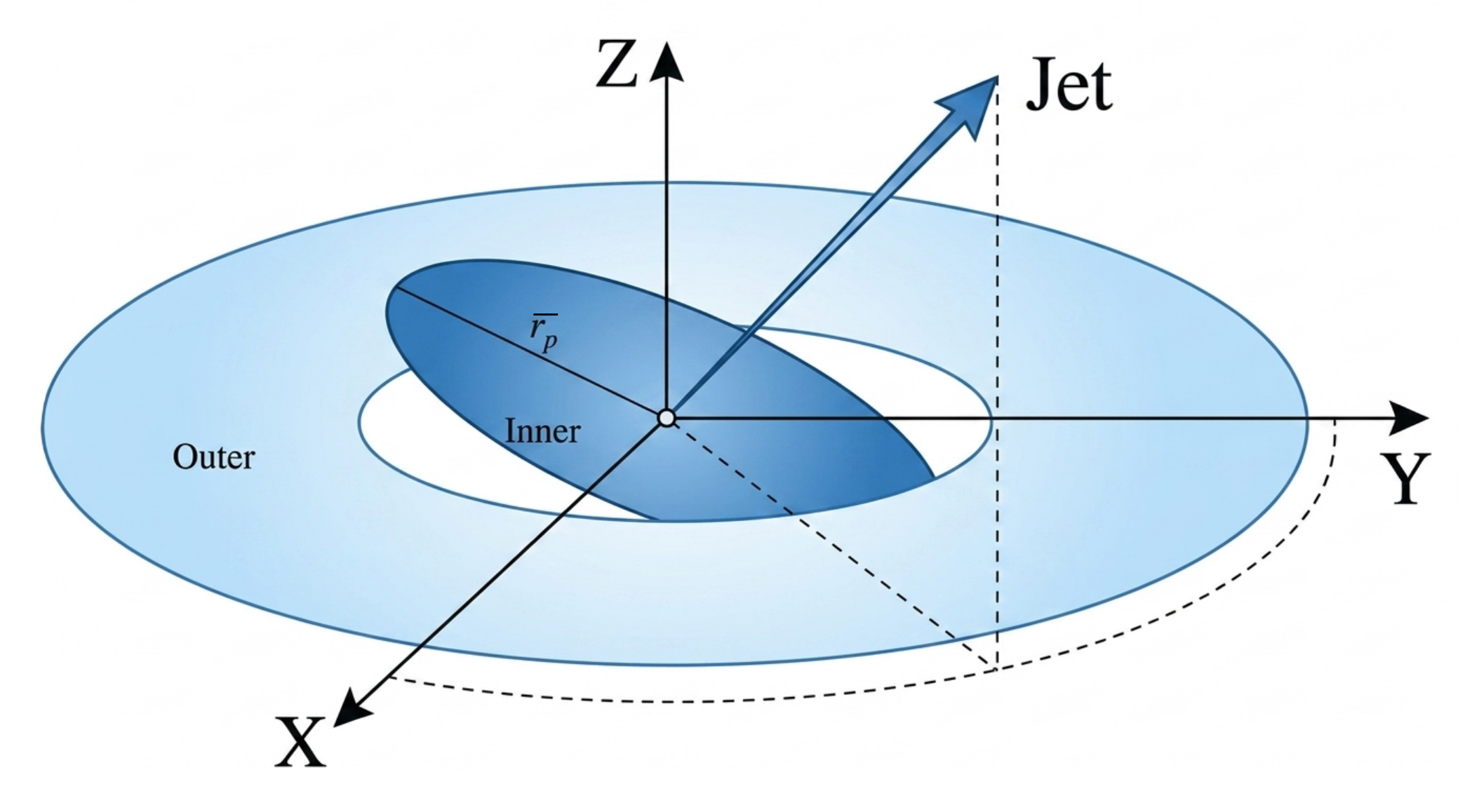}
\caption{We refer to Figure 1 from \cite{2010A&A...516A..16L}, in which the deep blue represents the inner disk and the light blue represents the outer disk. The radius of the inner disk is defined as the critical radius $\bar{r_{\rm p}}$. We adopt a coordinate system where the outer disk lies in the XY-plane, the Z-axis is aligned with the angular momentum of the outer disk, and the origin is placed at the black hole. In this model, the black hole, the inner disk, and the jet all precess together about the Z-axis.}
\label{fig:disk}
\end{figure*}

\clearpage
\appendix
\setcounter{figure}{0}    
\setcounter{section}{0}
\setcounter{table}{0}
\renewcommand{\thesection}{A\arabic{section}}
\renewcommand{\thefigure}{A\arabic{figure}}
\renewcommand{\thetable}{A\arabic{table}}
\renewcommand{\theequation}{A\arabic{equation}}

This appendix provides supplementary details on the precession model described in Section \ref{sec:Dis} and on the evolution of its solution. Appendix \ref{app:critical radius} derives the critical radius $\bar{r_{\rm p}}$ that separates the inner precessing disk from the outer non-precessing disk. Appendix \ref{app:model evolution} presents the evolution of the black hole mass, spin, accretion rate, effective precession radius, instantaneous precession period, and disk thickness ratio for the three episodes.

\section{Critical Radius $\bar{r_{\rm p}}$}\label{app:critical radius}

When the accretion disk angular momentum greatly exceeds that of the black hole and their angular momentum axes are misaligned, we adopt a two-zone disk geometry comprising an inner and an outer disk. The inner disk precesses with the black hole, while the outer disk does not precess (Figure \ref{fig:disk}; \citealp{2010A&A...516A..16L}). The inner disk is defined such that its angular momentum equals that of the black hole, allowing the two components to precess, and the radius at which this equality holds is designated the critical radius $\bar{r_{\rm p}}$. As the accretion process of the black hole continues, $\bar{r_{\rm p}}$ naturally increases over time.

For a compact-object (e.g., a black hole) that rotates with a dimensionless spin parameter, its angular momentum is
\begin{align}
    J_*=\frac{a_*G{M_*}^2}{c}.
\end{align}
The disk angular momentum is defined as
\begin{align}
    J_{\rm disk}=2\pi r^3 \sigma v_{\varphi},
    \label{eq:Jdisk(A)}
\end{align}
where $\sigma$ is the surface density of the disk and $v_{\varphi}$ is its orbital velocity. At any given time, we assume that the radial inflow rate of the disk matter is spatially constant and equals the accretion rate $\dot M_*$ of the black hole. The rate could be written as \citep{1980ApJ...238L.129S}
\begin{align}
    \dot M_*=2\pi r \sigma |v_r|,
    \label{eq:accretion(A)}
\end{align}
and the equation of hydrostatic equilibrium gives \citep{1973A&A....24..337S}
\begin{align}
    \frac{H}{R}=\frac{v_s}{v_{\varphi}}.
\end{align}
$\frac{H}{R}$ is the disk aspect ratio, where $|v_r|$ is the radial inflow velocity in the disk and $v_s$ is the velocity of sound. In the standard $\alpha_{\rm vis}$-disk model \citep{1973A&A....24..337S}, when the radius is much larger than the inner boundary radius $r_0$ of the disk (For $r<r_0$, the matter has no stable orbit and falls directly into the black hole without any observable signature. We can approximately consider the circular orbit corresponding to $r_0$ as the ISCO), we can approximately derive that
\begin{align}
    |v_r|=\alpha_{\rm vis} v_{\varphi} \left(\frac{H}{R} \right)^2,
    \label{eq:radial inflow velocity(A)}
\end{align}
follows from Equation (2.3) of \cite{1973A&A....24..337S}.

By substituting Equations \ref{eq:accretion(A)} and \ref{eq:radial inflow velocity(A)} into Equation \ref{eq:Jdisk(A)}, we obtain
\begin{align}
    J_{\rm disk}=\frac{\dot M_* r^2}{\alpha_{\rm vis} \left(\frac{H}{R} \right)^2},
\end{align}
then, through the local angular momentum of the disk equals that of the black hole $J_*=J_{\rm disk}|_{r=r_{\rm p}}$, In units of $r_{\rm g}=GM_{*}/c^2$, the critical radius $\bar{r_{\rm p}}$ could be expressed as
\begin{align}
    {\bar{r_{\rm p}}}^2 \equiv \left(\frac{r_{\rm p}}{r_{\rm g}} \right)^2=\frac{\alpha_{\rm vis} \left(\frac{H}{R} \right)^2 a_* c^3}{G \dot M_*}.
    \label{eq:critical radius(A)}
\end{align}

\clearpage
\section{Model Evolution Results}\label{app:model evolution}

\begin{figure*}[htbp!]
\centering
{\bf a}\includegraphics [width=0.45\columnwidth]{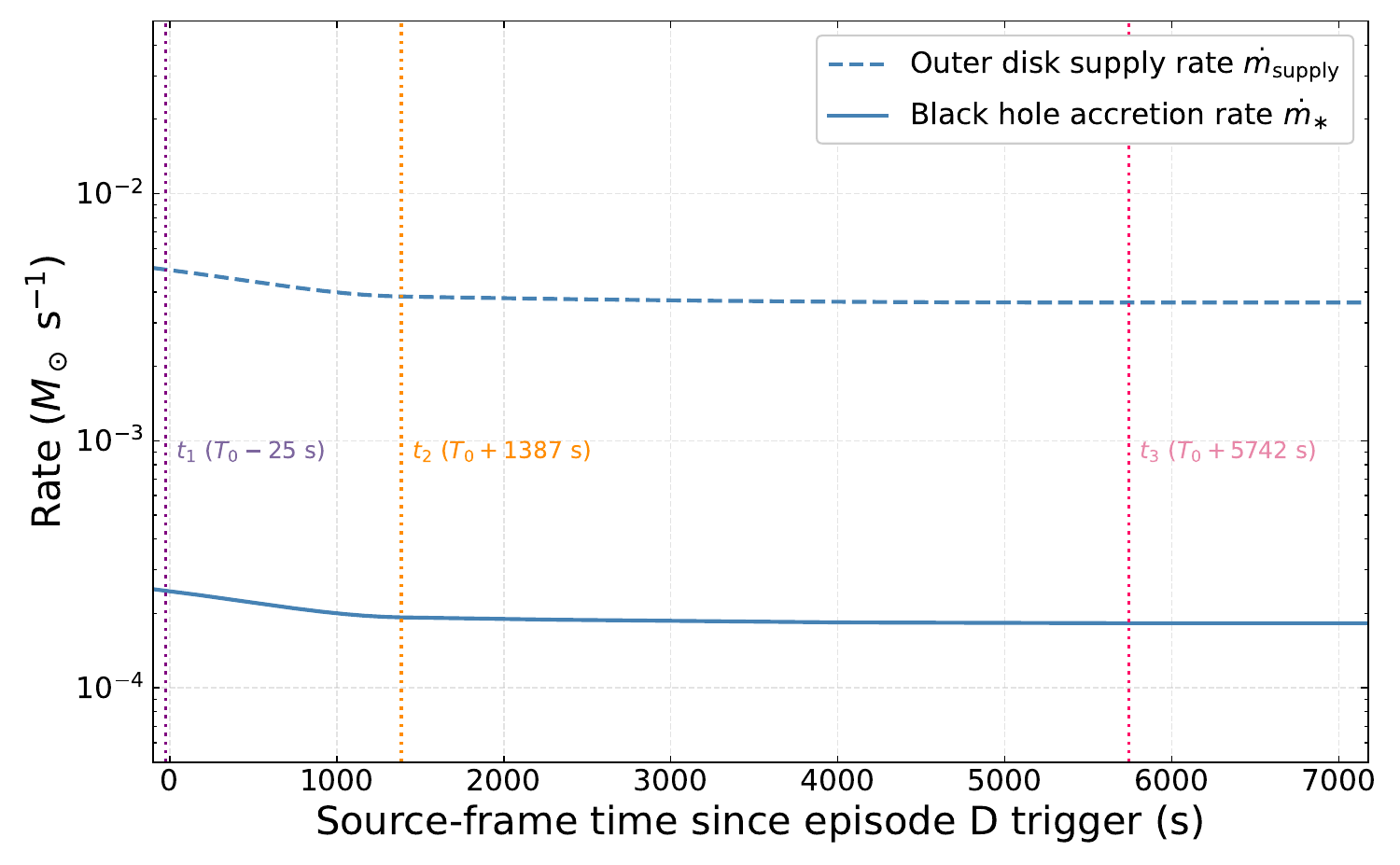}
{\bf b}\includegraphics [width=0.45\columnwidth]{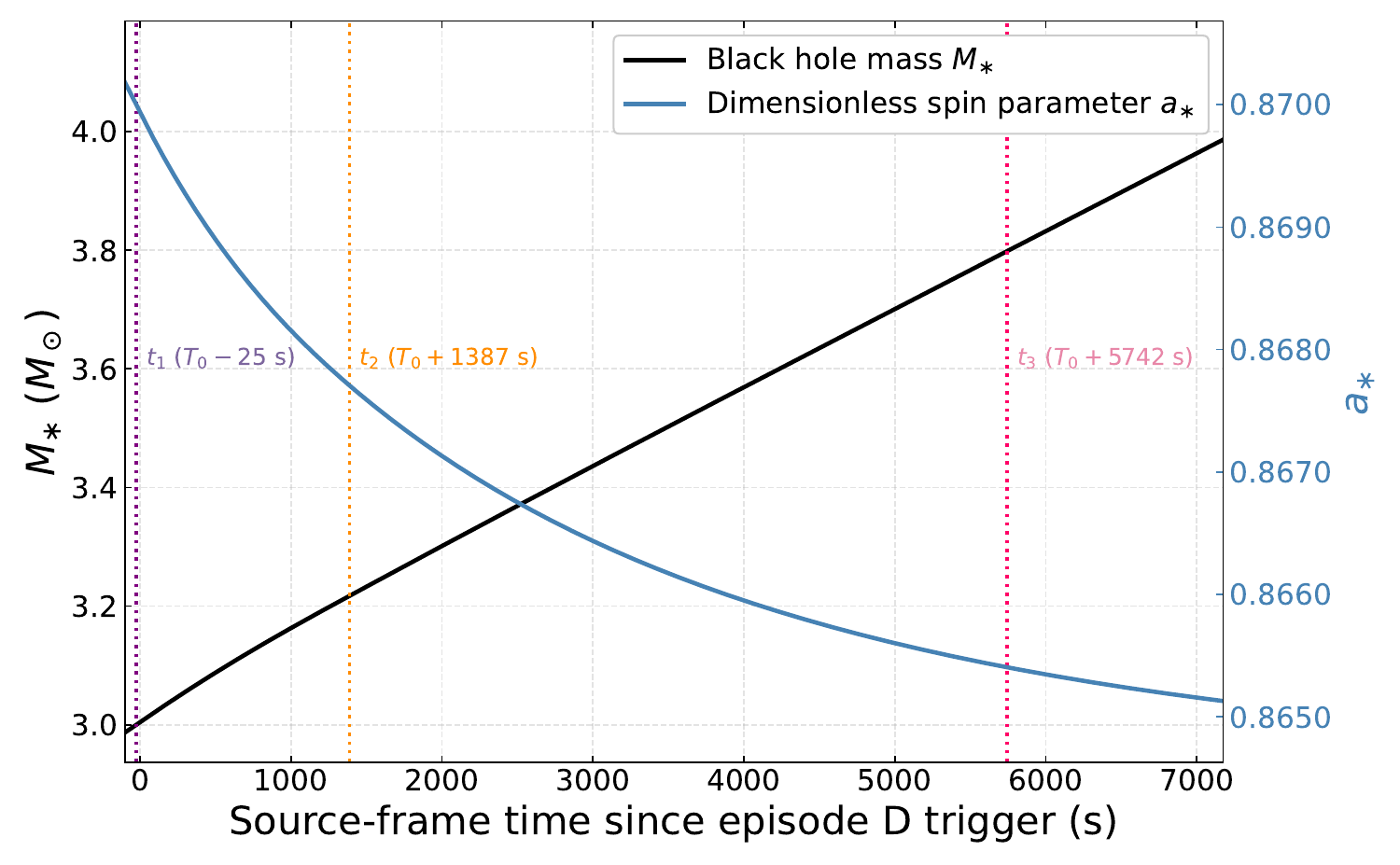}
{\bf c}\includegraphics [width=0.45\columnwidth]{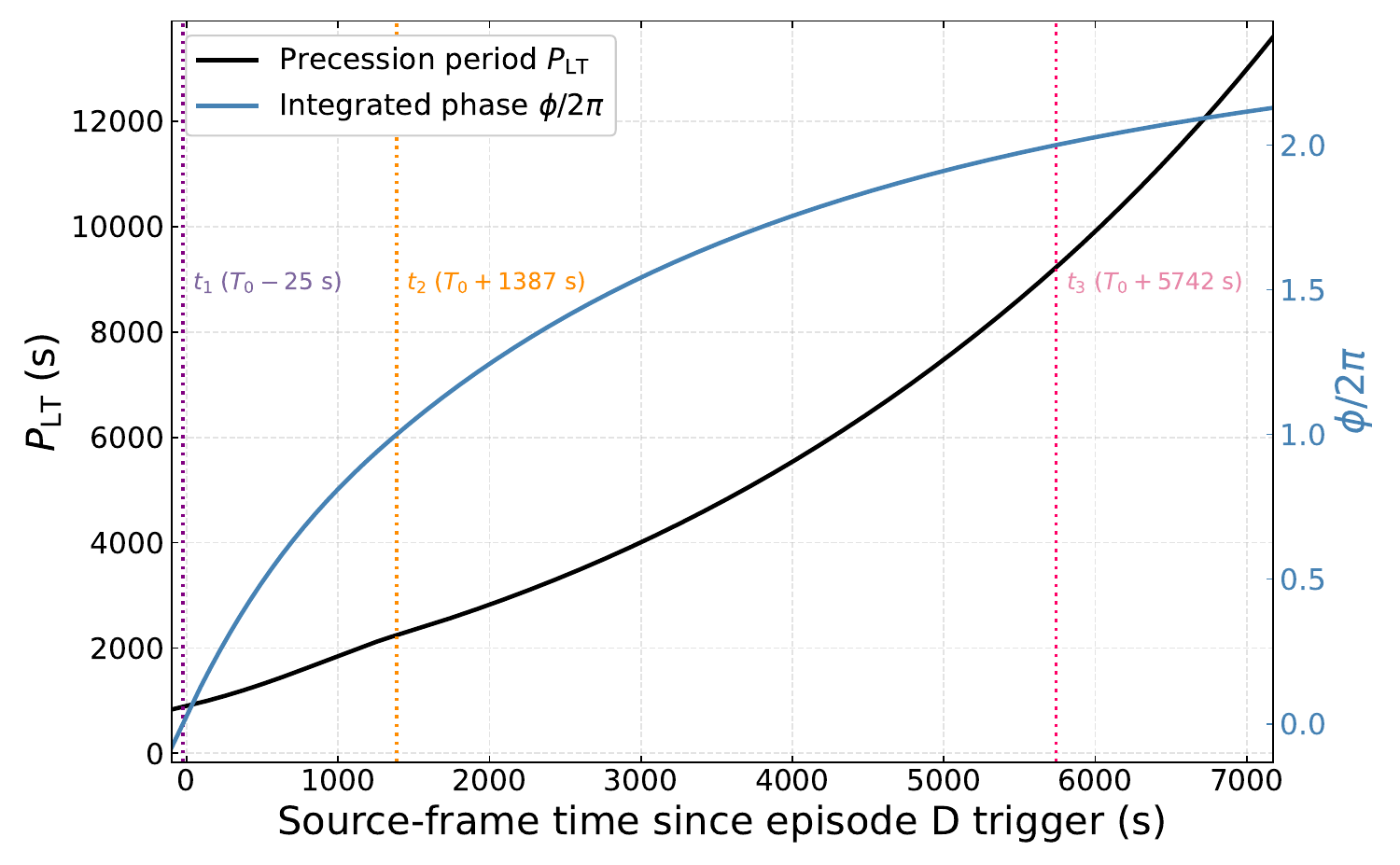}
{\bf d}\includegraphics [width=0.45\columnwidth]{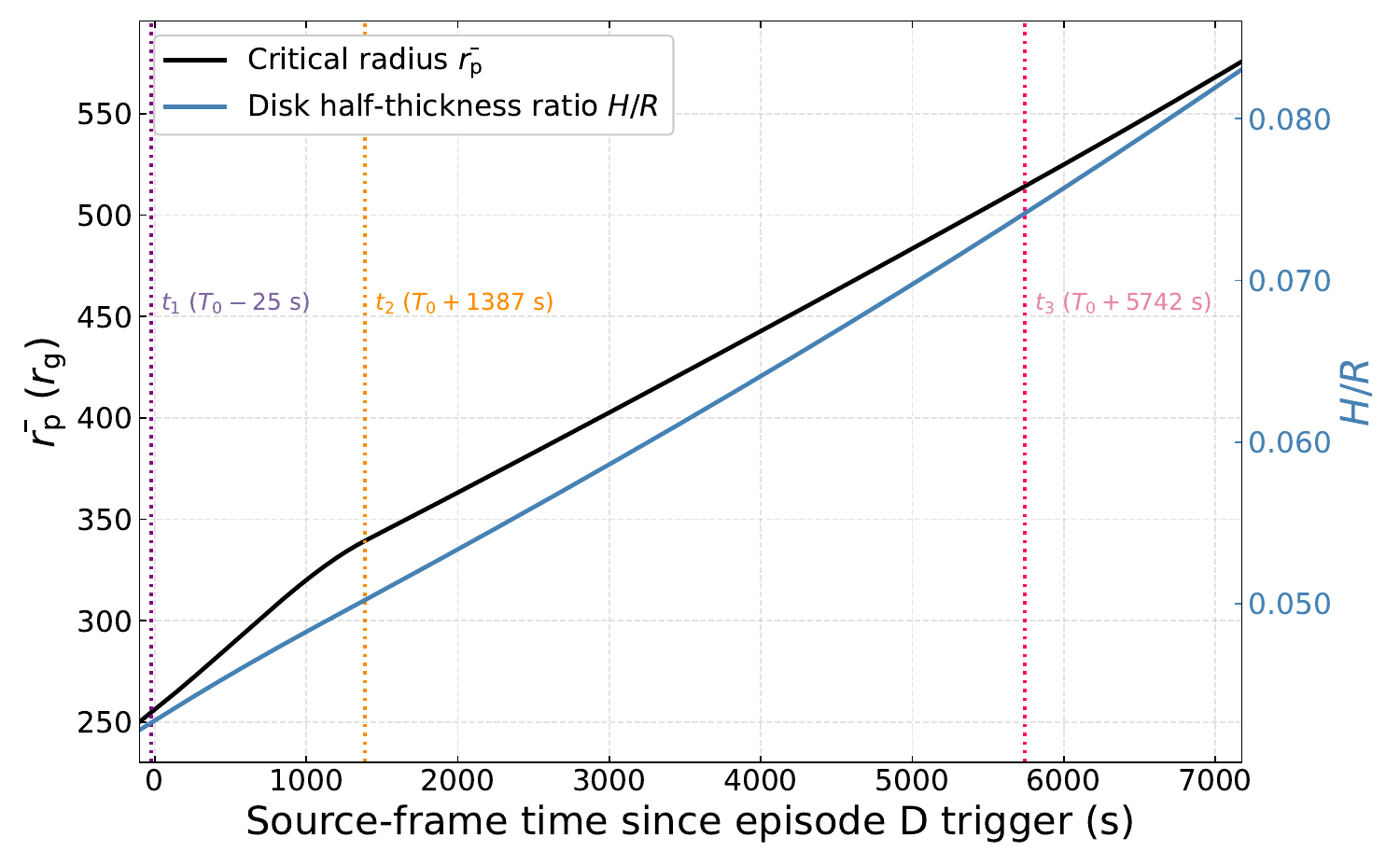}
\caption{{\bfseries Evolution of the precessing BZ-jet model without viscous transport delays for the three episodes of GRB 250702B.} {\bfseries (a)} Outer disk supply rate $\dot{m}_{\mathrm{supply}}$ and black hole accretion rate $\dot{m}_{*}$. {\bfseries (b)} Black hole mass $M_{*}$ and dimensionless spin $a_{*}$. {\bfseries (c)} Instantaneous Lense--Thirring precession period $P_{\mathrm{LT}}$ and cumulative precession phase $\phi/2\pi$. {\bfseries (d)} Critical radius (effective precession radius) $\bar{r_{\rm p}}$ and disk half-thickness ratio $H/R$. The vertical dashed lines mark the peak times of the three episodes. The supply rate nodes are inverted from the peak luminosities and interpolated. While $\bar{r_{\rm p}}$ and $P_{\mathrm{LT}}$ are forward computed from the continuous disk thickness law (Equation \ref{eq:H/R}), the disk thickness parameters $h_{0}$ and $n$ are fixed by the phase closure condition between adjacent peaks.}
\label{fig:theory}
\end{figure*}

We present the evolution of the precessing BZ-jet model without viscous transport delays for the three episodes of GRB 250702B in Figure \ref{fig:theory}. The model switches off the viscous transport delay of the accretion disk, so that the outer disk supply rate $\dot{m}_{\mathrm{supply}}$ is directly converted into the black hole accretion rate $\dot{m}_{*}$ through a parameterized disk wind correction (Equation \ref{eq:wind}). For the initial spin $a_{*,1}\sim0.87$, the transmission fraction is about $0.0501$. The supply rate nodes are initialized from the three peak luminosities and connected by piecewise cubic Hermite interpolation, and are held constant after $t_3$. Because we do not take viscous delay into account, $\dot{m}_{\mathrm{supply}}$ and $\dot{m}_{*}$ share the same temporal structure, and their difference mainly reflects the disk wind loss, with only about $5\%$ of the outer disk supply reaching the black hole. The accretion rate decreases smoothly; therefore, the three observed episodes do not require three strong episodes of accretion (Figure \ref{fig:theory}a).

The black hole mass $M_{*}$ and dimensionless spin parameter $a_{*}$ are advanced by the conservation Equations \ref{eq:mass} and \ref{eq:spin} from \citet{2017ApJ...849...47L} with a time step $\Delta t = 1\ \rm{s}$ (Figure \ref{fig:theory}b). The mass growth is driven by accretion, whereas the mild spin decrease reflects the continuous extraction of rotational energy by the BZ process.

We do not equate the quiescent time intervals with the instantaneous precession periods at the three episodes. Instead, calculating the periods by cumulative precession phase Equation \ref{eq:phase}. Adopting $\alpha_{\rm vis} \approx 0.05$, the phase closure fitting yields Equation \ref{eq:H/R}, where $h_0 = 0.04263$ and $n = 2.34564$. Then calculate the disk half-thickness ratio $H/R$. Finally, following Equations \ref{eq:LT} and \ref{eq:critical radius(A)}, the $\bar{r_{\rm p}}$ and $P_{\rm LT}$ could be obtained through forward calculation (Figures \ref{fig:theory}c and \ref{fig:theory}d).

It should be emphasized that this model constrains only the three peak times ($t_1$, $t_2$, and $t_3$) and the quiescent intervals, and does not include the full observational errors, spectral evolution, or background treatment. In addition, the visibility function $V(t)$ is a smooth top-hat approximation with an edge width of $\Delta\theta=0.04^{\circ}$, and no explicit Lorentz factor, spectral shape, or off-axis Doppler factor is computed. In a word, Figure \ref{fig:theory} should therefore be understood as displaying that, within the non-viscous transport delay precession BZ framework, there exists an internally consistent set of central engine and precession geometry parameters that can simultaneously satisfy the times, peak luminosities, and quiescent intervals of the three episodes of GRB 250702B, but it does not constitute a unique progenitor or accretion disk solution.

\end{document}